# Size-Induced Phase-Boundary in Lead Zirconate Free Sheets

Umair Saeed*, Yousra Mazloum, David Pesquera, Kumara Cordero-Edwards, Kapil Gupta, Bernat Mundet, César Magén, Hugo Aramberri, Jorge Íñiguez-González, Guillaume F. Nataf, Vinh Ta-Phuoc, Judith Oró, Belén Ballesteros, Jessica Padilla, Jose Santiso, Gustau Catalan, Anna K. Ott*, Felip Sandiumenge*

U. Saeed, D. Pesquera, K. Cordero-Edwards, K. Gupta, B. Mundet, B. Ballesteros, J. Padilla, J. Santiso, G. Catalan

Catalan Institute of Nanoscience and Nanotechnology (ICN2), CSIC and BIST, Campus UAB, 08193 Bellaterra, Catalonia, Spain.

U. Saeed

Department of Energy Conversion and Storage, Technical University of Denmark, Anker Engelunds Vej 1, Kongens Lyngby 2800, Denmark.

Y. Mazloum, G. F. Nataf, V. Ta-Phuoc, A. K. Ott

GREMAN UMR7347, CNRS, University of Tours, INSA Centre Val de Loire, Tours, France.

C. Magén

Instituto de Nanociencia y Materiales de Aragón (INMA), CSIC-Universidad de Zaragoza, 50009 Zaragoza, Spain.

H. Aramberri, J. Íñiguez-González

Smart Materials Unit, Luxembourg Institute of Science and Technology, Esch-sur-Alzette, Luxembourg.

J. Íñiguez-González

Department of Physics and Materials Science, University of Luxembourg, Belvaux, Luxembourg.

J. Oró, F. Sandiumenge

Institut de Ciència de Materials de Barcelona (ICMAB-CSIC), Campus de la UAB, 08193 Bellaterra, Catalonia, Spain.

G. Catalan

Institució Catalana de Recerca i Estudis Avançats (ICREA), Barcelona, Catalonia, Spain.

Corresponding authors:

U. Saeed: umasa@dtu.dk

A. K. Ott: anna.ott@univ-tours.fr

F. Sandiumenge: felip@icmab.es

**Abstract**

Although understanding the role of size in triggering polar transitions in antiferroelectrics offers promising fundamental and technological opportunities, a complex and highly sensitive energy landscape complicates deterministic control over phase formation. Here, near-field infrared optical microscopy and complementary local probes are combined with first-principles calculations and electron diffraction to track the intricate phase evolution in freestanding sheets of the prototype compound lead zirconate ($PbZrO_3$) down to 5 nm. With decreasing thickness, the longitudinal optical phonon shifts continuously to higher frequencies. Calculations attribute this behavior to a progressive weakening of the antiferroelectric order. Electron diffraction and atomic imaging corroborate this trend and unveil a complex, multicomponent polar texture akin to a morphotropic phase boundary. These results provide fundamental insights that pave the way for deterministic manipulation of polar orders at the nanoscale in flexible antipolar materials.

# Introduction

Size effects in materials, essentially the impact of free surfaces on their structural and physical properties, constitutes a fundamental aspect of solid-state physics of particular relevance to device miniaturization. In this context, antiferroelectrics (AFEs) are nowadays attracting strong interest owing to their high potential for dielectric energy-storage capacitors [1-3] and neuromorphic memories [4]. In such applications, the energy storage and memory functionalities are driven by phase transitions between different anti-polar and polar states, following intricate pathways at the atomic level [5-7]. Size effects in epitaxial films are commonly associated with a critical thickness, understood as a sharp boundary between bulk- and surface-dominated states, as exemplified by epitaxial ferroelectrics (FEs), where ferroelectricity is suppressed below a critical thickness giving way to a paraelectric state [8-10]. In AFEs, whose functionality relies on the delicate competition between antipolar and polar states, the impact of size is far less understood.

$PbZrO_3$ (PZO), considered as the archetypal AFE, adopts an orthorhombic (*Pbam*) below ~505 K that combines antiparallel lead displacements with octahedral tilts [11,12]. However, first-principles calculations reveal a subtle energy landscape in which AFE, FE and ferrielectric (FiE) polymorphs–differing in their octahedral tilts and lead displacements–lie close in energy and are connected by low-energy paths [13-18]. This favors transient states, phase mixing and transitions with an order–disorder (rather than displacive) character [14,19,20], and has even called into question the nature of the PZO ground state [15,18]. Consequently, this subtle balance makes PZO particularly susceptible to perturbations such as strain, electric fields and surface tension at reduced dimensions. A concise review on structural specificities relevant to this work is given in Supplemental Note S1.

In epitaxial systems, early experimental studies [21] and first-principles calculations (DFT) [22] revealed that below a critical thickness, the impact of the free surface drives the AFE phase into a tetragonal FE phase. More recent experiments confirm the tendency toward a FE state, but they unveil a more complex behavior than that captured by theory, with transitional phases bridging the antipolar and polar states [23-25]. Notably, the thickness-dependent phase trajectory observed in epitaxial films is remarkably similar to that observed in the electrically driven transition [26]. These studies, however, cannot disentangle the intrinsic size effect from the influence of epitaxial clamping by a substrate. In this context, the development of fabrication techniques to obtain substrate-free, ultrathin, freestanding single crystalline films [27] not only enables tuning of surface tension effects in complex oxide free sheets [28,29], but also opens the door to exploiting the phase-competing physics of AFE materials in flexible multifunctional devices [30,31].

In this work, we track the phase evolution of PZO free sheets as a function of the thickness–that is, the increasing weight of surface tension–and disentangle the polar and octahedral tilting components of the resulting phase mixtures. To this end, we combine scattering-type scanning near-field optical microscopy (s-SNOM) and switching spectroscopy in piezoresponse force microscopy (SS-PFM) with density functional theory (DFT) calculations, electron diffraction (ED) along different zone axes and atomic resolution imaging, including the oxygen sublattice. Nanoscale infrared spectra measured by s-SNOM reveal a continuous blue shift of the longitudinal optical (LO) phonon with decreasing thickness that cannot be accounted for by the sheet geometry alone. DFT calculations explain this shift by a progressive transition from the AFE to the FE orders, which is corroborated by ED. However, ED and atomic-resolution imaging also unveil a much more complex picture, in which several polymorphs, emerging in-phase tilts and partial disorder, coexist at the nanoscale. Our results show that in contrast with epitaxial films, AFE free sheets evolve through multicomponent phase boundary driven by the relaxation of built-in epitaxial stresses and the increasing impact of surface tension.

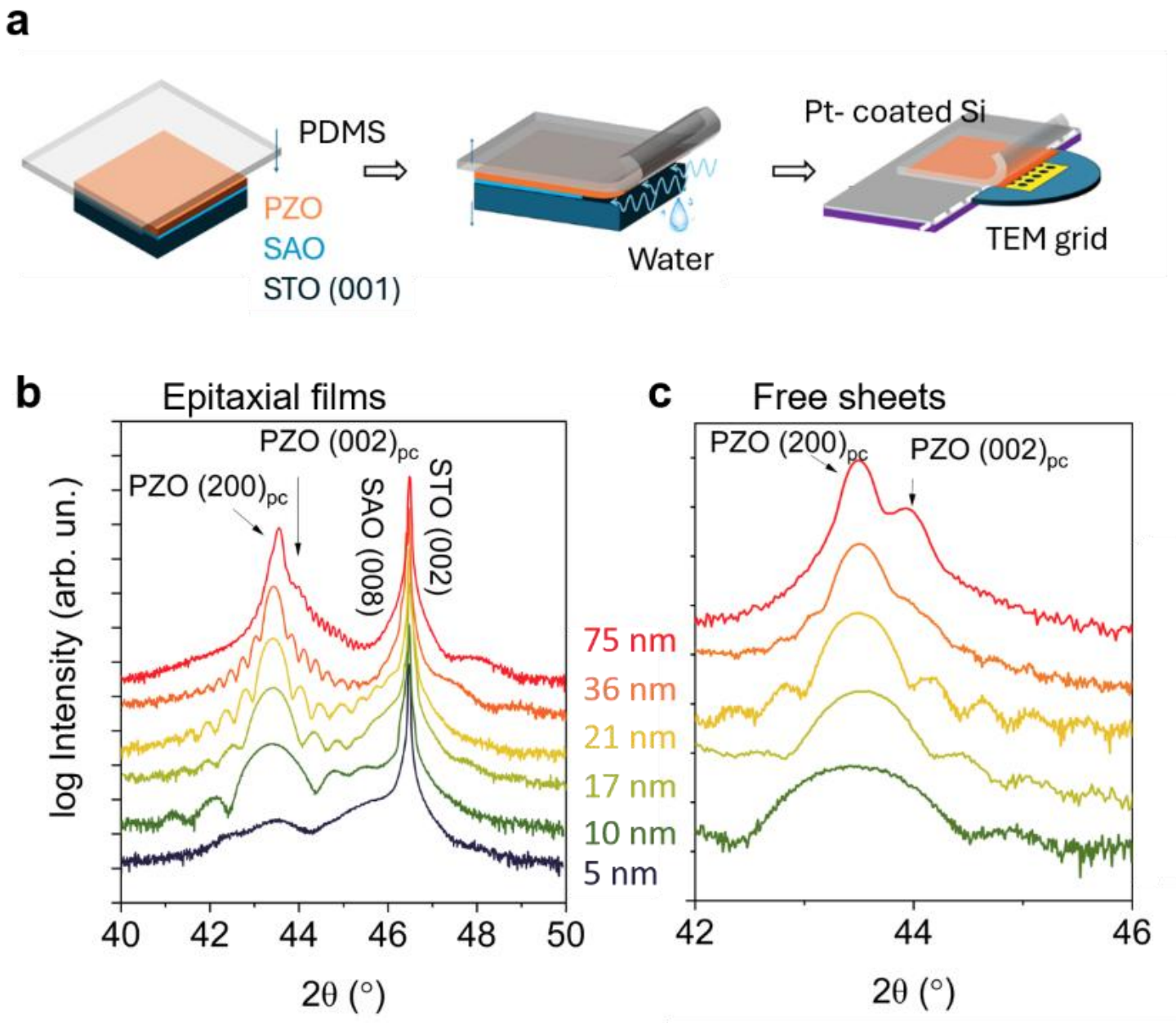

**Figure 1**: Fabrication and average structure of $PbZrO_3$ free sheets. a) Different steps involved in the release of PZO epitaxial films grown on water soluble SAO and their transfer to $SiN_x$ holey grids. b) θ-2θ scans of the epitaxial films with different thickness and, c) corresponding released free sheets. The spectrum corresponding to the 5 nm thick sheet is omitted due to the weak intensities of the observed reflections.

## Results and Discussion

**Figure 1a** illustrates the step sequence employed for the preparation of the PZO free sheets (see Methods). The excellent crystalline quality of the epitaxial films (Figure 1b) and the corresponding released sheets (Figure 1c) is evident from the thickness oscillations observed in the X-Ray diffraction (XRD) θ-2θ scans. In both, the peak around 2θ ~ 43 degree in the 75 nm thick samples is consistent with the (200) reflection (*a*-domains) of the AFE (*Pbam*) structure, and the shoulder on the higher angle side can be assigned to (002) (*c*-domains) –note that the *pseudo*cubic setting is used throughout this work. Upon decreasing thickness, the latter rapidly vanishes while the main reflection broadens. According to electron diffraction and imaging experiments discussed below, this evolution of the volume-averaged XRD signal just provides a coarse fingerprint of an evolving polymorphic mixture coherently strained by the common *pseudo*cubic scaffold.

The functional properties of the free sheets are measured by SS-PFM (Figure S1). Both the on- and off-field loops were studied to capture the AFE to FE phase transitions as well as the switching of the coexisting FE phases. The on-loops in the thicker sheets (75 and 36 nm) show an abrupt jump in amplitude (due to the piezoelectricity of the FE phase), marking the AFE to FE transition. The off-loops in these sheets still show some FE behavior indicating the coexistence of the dominant AFE state with polar order. In contrast, thinner sheets do not show this jump in the on-loops and, both on- and off-loops are typical FE-like. These results suggest that the 75 and 36 nm free sheets consist of both the AFE and FE phases, while the thinner PZO sheets (below 21 nm) are overwhelmingly FE. This behavior contrasts with epitaxial films which show antiferroelectricity down to 13 nm under compressive strain [32], and 9 nm under tensile strain [33].

To further investigate the size-induced AFE to FE phase transition in the free sheets we employ optical spectroscopy techniques [34,35]. In consistency with SS-PFM measurements, the Raman spectra corresponding to free sheets thicker than 36 nm resemble the bulk AFE PZO one (Figure S2). Since obtaining a Raman signal for thinner membranes was very challenging, we performed s-SNOM combined with pseudoheterodyne detection for quasi background-free measurements [36]. s-SNOM provides wavelength-independent sub-20 nm spatial resolution thanks to the optical near-field enhancement at the apex of a sharp, laser illuminated, metal coated atomic force microscopy tip.

For these measurements, we transferred 75, 21, 10 and 5 nm thick PZO samples onto Si/$SiO_2$/Metal substrates. The metallic layer on the substrate has been chosen on purpose to exploit the effect of epsilon near zero (ENZ) modes on the s-SNOM signal. For such free sheets with deep subwavelength thickness (<100 nm), the s-SNOM signal is dominated by non-propagating surface phonon polaritons (SPhPs) resulting from the coupling of photons with optical phonons [37,38]. These hybrid optical modes appear at the interface between the PZO free sheet and the metallic substrate. With decreasing the free sheet thickness to deep-subwavelength scale, the SPhPs modes at each interface, i.e. (air/PZO) and (PZO/metal), hybridize and form two branches, with symmetric and antisymmetric distributions of the normal component of the electromagnetic field with respect to the sheet center. The antisymmetric mode is lower in energy and propagates with a momentum significantly larger than in electromagnetic waves of the same frequency in free space. When the free sheets’ thickness is reduced, the symmetric mode is pushed towards higher energies and approaches the LO phonon frequency, where the permittivity is zero, and it becomes an ENZ mode. Probing phonons close to this frequency then leads to an enhancement of the s-SNOM signal, and thus enables measuring thin membranes down to 5 nm (Figure 2).

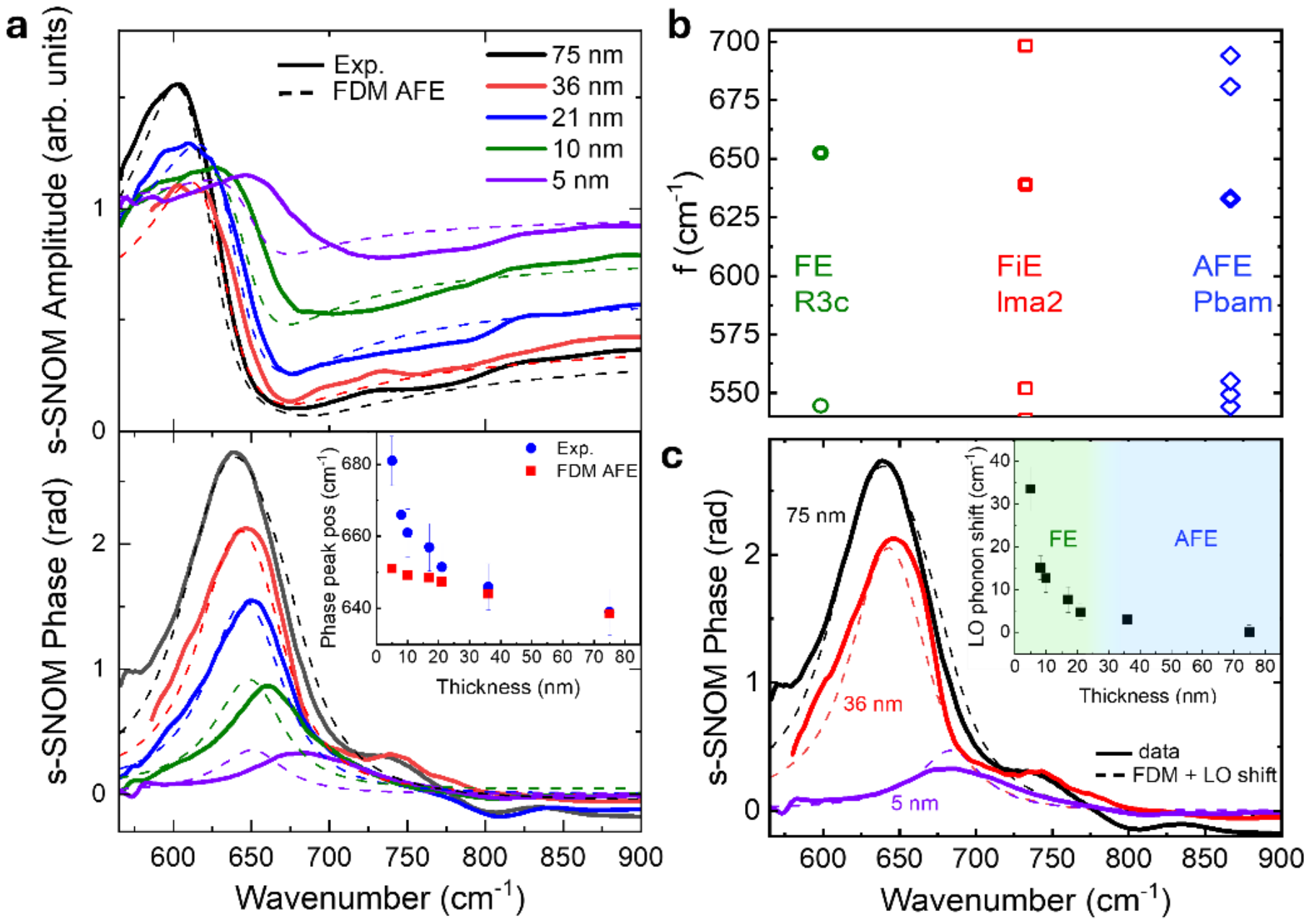

**Figure 2:** Experimental and modeled s-SNOM results. (a) Measured and finite dipole model (FDM) simulation of s-SNOM amplitude and phase for different PZO membrane thicknesses considering AFE PZO. The line color code is the same for the experimental and modeled curves. The inset shows the fitted experimental and modeled phase peak position. (b) Phonon mode frequencies for rhombohedral FE, the FiE and AFE bulk PZO for the [001] direction within the Brillouin zone calculated by density functional theory. The [001] direction that is observed in our s-SNOM experiments. (c) Experimental data and FDM model by taking phase transition induced shift of the LO phonon mode into account. The inset shows the LO phonon mode shift required to fit the data accurately with the FDM.

We performed s-SNOM spectroscopy on the free sheets in the range from ~550 to 900 $cm^{-1}$. All measurements were normalized by taking a background spectrum of the metalized substrate on the same sample as reference. We observe a s-SNOM signal for all sheets, even down to 5 nm thickness, with a clear peak visible around 650 $cm^{-1}$ (Figure 2a). Using s-SNOM imaging –where the sample surface is raster-scanned at this frequency– we confirmed a uniform signal across the free sheets, observing a clear contrast in the s-SNOM amplitude and phase for all samples (Figure S2). Interestingly, this peak shows a strong thickness dependence, shifting from ~640 $cm^{-1}$ for the 75 nm sample to 680 $cm^{-1}$ for the 5 nm sample (Figure 2a).

To explain this behavior, we employ the finite dipole model (FDM) [39] using bulk AFE PZO phonon oscillators as a reference to simulate the s-SNOM amplitude and phase signals (see Figure S3 for details). As expected from ENZ modes, our simulations predict a blue shift of the observed phonon mode with decreasing free sheet thickness (Figure 2a). To further test the validity of our FDM model and confirm that the shift is indeed a real feature independent of the model, we use a finite element model (FEM) with exactly the same parameters to describe the sample, e.g. type of the metal layer, free sheet thickness etc. As shown in Figure S3 the finite dipole and finite element models yield identical results. Our FEM further confirms that we probe the out-of-plane direction with respect to the sample surface as the electric field is confined to the tip apex and oriented along the axis perpendicular to the sample surface, see Figure S3. However, while the FDM matches our experimental data very well for thicker films, it fails to describe the data correctly at film thicknesses <30 nm, where the experimental blue shift is much more pronounced than expected from simulations (inset in Figure 2a).

To further investigate this effect, we perform density functional theory (DFT) calculations of the phonon mode frequencies for three different PZO structures [18]: the FE *R3c*, the ferrielectric *Ima2*, and the AFE *Pbam* (Figure 2b). Because the metallic substrate causes the s-SNOM measurements to probe the out-of-plane [001] direction, the calculated longitudinal optical (LO) phonon frequencies —characteristic of Zr–O stretching within the $ZrO_6$ octahedra [40]— are lower in the AFE *Pbam* phase (633 $cm^{-1}$) than in the FE *R3c* phase (653 $cm^{-1}$) (Figure 2b). To the best of our knowledge, there are no experimental reports on phonon modes in pure $PbZrO_3$ in the FE (*R3c*) phase that could be used for comparison. However, Ref. [41] reports a LO phonon mode frequency for $PbZr_{0.75}Ti_{0.25}O_3$ (PZT)–a ferroelectric isomorph very close to pure $PbZrO_3$–which is 50 $cm^{-1}$ higher than the LO mode in the AFE PZO, while the TO phonon mode frequency lies at a very similar frequency of ~530 $cm^{-1}$. This is in perfect agreement with our DFT simulation, suggesting that indeed with s-SNOM we observe ferroelectric PZO contributions starting at thicknesses <36 nm. If we now take such a phase transition induced shift of the LO phonon mode frequency into account (of ~33 $cm^{-1}$ for the 5 nm thick free sheet), i.e. an increased LO-TO splitting, our FDM simulations of amplitude and phase are in perfect agreement with our experimental data (Figure 2c). The physical origin of this shift in LO frequency in the AFE phase can arise from changes in bond length and bond angle as well as changes in the long-range dipole-dipole interaction induced by the increasing impact of surface tension in the thinner free sheets [42].

While local dipoles align in the FE phase leading to a non-zero net polarization, in the AFE phase neighboring dipoles oppose each other resulting in a partial cancellation of the dipolar fields [43]. The LO-TO splitting investigated here–defined as the frequency difference between the longitudinal and transverse optical phonons–depends strongly on Born effective charges and dielectric screening, which are in turn sensitive to polarization-related changes [44]. Thus, the different electrostatic contribution to the phonon frequencies yields a larger LO-TO splitting in the FE phase than in the AFE phase. By comparing the FE (*R3c*), FiE (polar but with a smaller polarization than the *R3c* phase) and AFE (*Pbam*) polymorphs of PZO, our DFT calculations confirm that the LO-TO splitting scales with the polar component, and is largest in the FE state. This behavior agrees with the present s-SNOM measurements and prior experimental observations in PZT (Figure 2b). [41] Furthermore, because the FiE phase shares the same tilt system as the AFE structure, the pronounced upshift in phonon mode frequency relative to the AFE phase (Figure 2b), indicates that the material’s behavior is governed by the AFE vs. FE character rather than its specific crystal symmetry. It is worthy to note that, in consistency with SS-PFM results (Figure S1), these measurements also demonstrate that the size-induced AFE to FE transition is gradual, rather than abrupt as commonly observed in epitaxial thin films. This difference points to significant impact of surface tension in the absence of the epitaxial constraint.

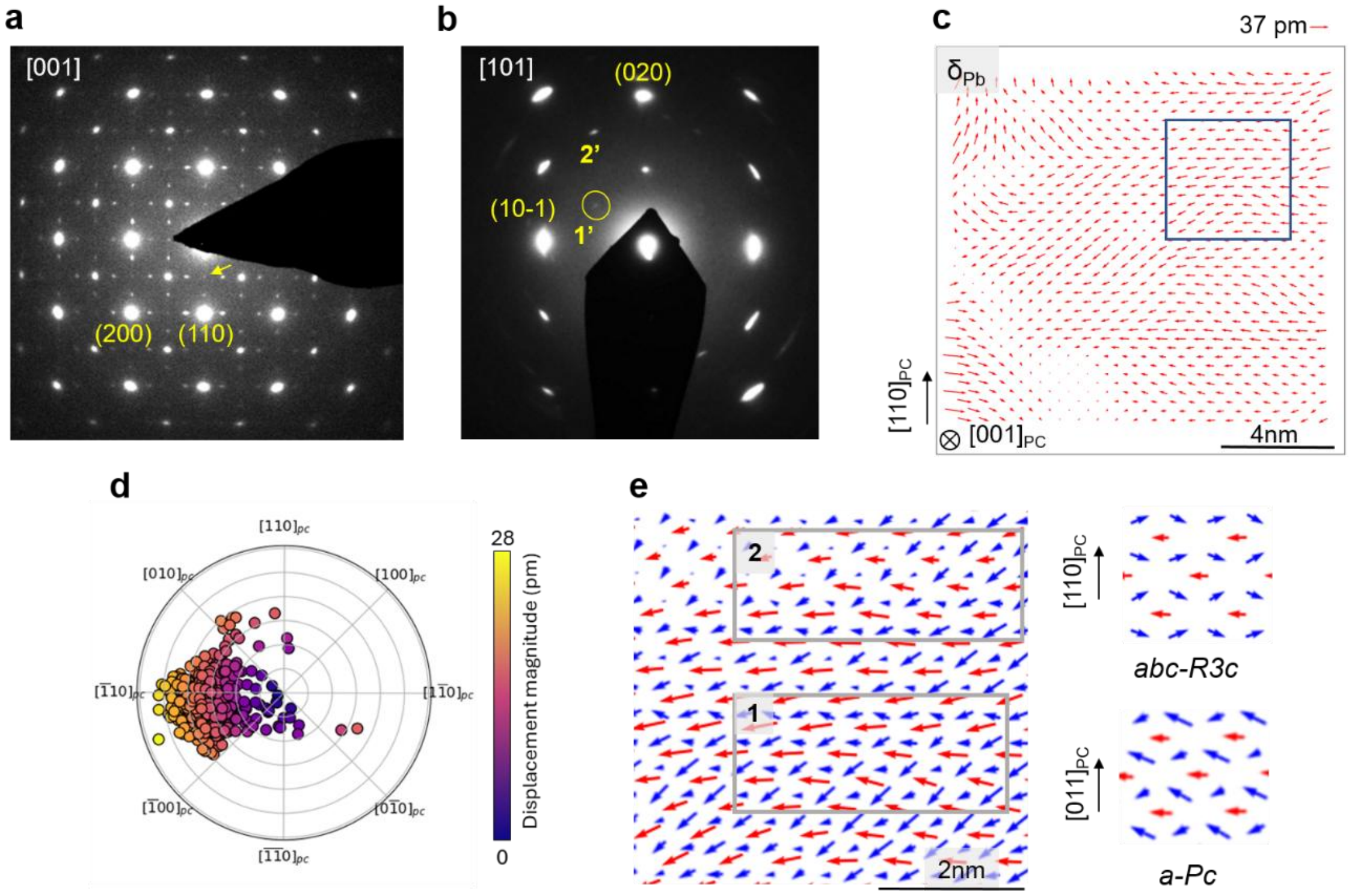

Figure 3: Structure and polar texture of 36 nm thick PZO free sheets. (a,b) [001] and [101] zone axis ED patterns obtained from a 36 nm thick sample. In (b), reflections labeled **1’** and **2’** correspond to half-order reflections ½(11-1), and ½(13-1), respectively. Kinematical simulations (not shown) indicate that **1’** (with $h=k$) is exclusive to the *Pbam* ($a^-a^-c^0$) structure, but not allowed in the *R3c* space group. The circled **1’** reflection is hardly visible in the Figure. Note the strong diffuse scattering normal to the **g**-vectors. (c) Lead displacement map ($\delta_{Pb}$). (d) Polar plot of lead displacements. Brightness is proportional to the length of the projected displacement vector. (e) Magnified view of the squared region marked in (c) with superposed oxygen displacements ($\delta_O$, blue vectors). Grey rectangles highlight specific regions to facilitate phase identification. Right panels show simulated $\delta_{Pb+\delta O}$ patterns corresponding to the *a,b,c*-oriented *R3c* and *a*-oriented *Pc* structures.

In order to get insight into the phase content and the microstructure of the free sheets, we further employed ED and atomic imaging procedures. Figure 3a shows the [001] zone axis ED pattern obtained from the 36 nm thick sample. The pattern features weak ¼(*hk*0) reflections along the two mutually perpendicular $<hh0>^*$ directions, indicating the coexistence of 90 degree domains of the AFE *Pbam* structure. Analysis of the relative intensities between reflections arising from the AFE modulation and the fundamental ones (caused by the *pseudo*cubic scaffolding), indicates a poor development of the AFE order (see Figure S4). This result is indeed consistent with the SS-PFM results showing a clear FE contribution in free sheets of this thickness. Below we inquire into possible signatures of additional phases accompanying the AFE order.

The $M_1$-type ½(110) reflection (arrowed in Figure 3a) is not allowed in the *Pbam* symmetry, while the ½(1-10) does occur with a very weak intensity. Thus, the peak at ½(110) should be attributed to the coexistence of 90 degree domains. However, from kinematical calculations we find the observed intensity is larger by more than a factor of two than the theoretical one. This observation is interesting because it would suggest that the intensity observed at ½(110) is contributed by an $M_1$-point instability, a characteristic fingerprint of intermediate states in both pure and Ti-substituted PZO [45-49]. Atomic imaging below provides further insight into this aspect.

According to first-principles calculations, the *R3c* phase is a strong FE candidate to coexist with the AFE state [13,14]. Unfortunately, since the $a^-a^-a^0$ (*Pbam*) and $a^-a^-a^-$ (*R3c*) tilt systems produce coincident ½(*hkh*), $h \neq k$, reflections, in the presence of the *Pbam* phase it is not possible to discern the occurrence of the *R3c* one by simple indexing. Such half-order reflections are indeed observed in the [101] zone axis ED pattern, as illustrated by reflections labelled **1’** and **2’** in Figure 3b, although their intensity is very weak. The pattern exhibits strong diffuse scattering at the fundamental *pseudo*cubic reflections, which we attribute to strains and rippling inherent to thin freestanding sheets and to misfit strains between polymorphs sharing the common *pseudo*cubic scaffolding.

We gained a deeper understanding on the local atomic structure of the free sheet by employing oxygen-sensitive annular bright field (ABF) STEM imaging. The polar and antiferrodistortive components of the structure were determined by mapping the Pb ($\delta_{Pb}$) and O ($\delta_O$) displacements (see Figure S5 for the source image and corresponding $\delta_O$ map). As can be seen in Figure 3c, Pb displacements draw a heterogeneous pattern with varying magnitude and orientation (average displacement is of 15.6 ± 5.3 pm). However, orientations draw a marked texture along the [1-10] direction (Figure 3d), which is a polar component common to all known low-energy polymorphs [13]. These observations suggest that the AFE order in the free sheets develops within a partially ordered nano-scale polar texture, reminiscent of the “polar slush” model proposed to describe relaxor ferroelectrics [50,51].

To aid phase recognition in such a complex texture, we show a magnified view of the boxed area in Figure 3c (Figure 3e) with the δO map superimposed on it. The right panels illustrate the combined $\delta_{Pb}+\delta_O$ maps corresponding to the rhombohedral a,*b,c*-oriented *R3c* and monoclinic *a*-oriented *Pc* structures, computed from simulated ABF images (Figures S6 and S7). Differences among them are subtle, the only distinguishing feature being that, while in the rhombohedral phase all oxygen atoms are equally shifted, in the monoclinic phase displacements alternate around the Pb atom. Careful inspection of Figure 3e shows continuous variations between those patterns. In the rectangle labelled **1**, for instance, lead displacements are larger (~19 pm) and oxygen displacements around the cation are similar, which makes this region closer to the *a,b,c-R3c* structure. On the other hand, within window **2**, oxygen displacements are grouped in two shorter and two larger ones around Pb cation, while Pb displacements are smaller, making this pattern closer to the *a-Pc* one. The identification of this phase aligns with the intensity observed at ½(110) (Figure 3a) and the emergence of a transient monoclinic state, as further substantiated in the following analysis of thinner samples.[49]

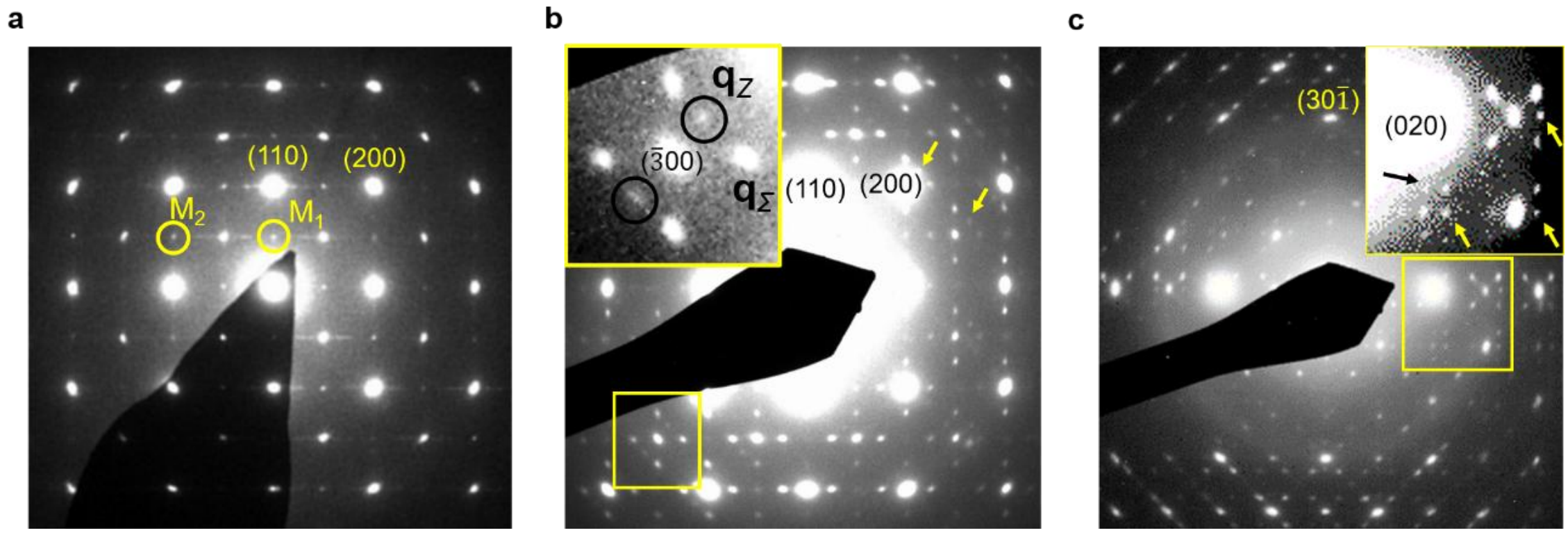

**Figure 4: Phase composition of the 17 nm thick free sheet**. (a) [001] zone axis ED of a region exhibiting intensity diffuse streaks along the [1-10]* reciprocal space direction, coexisting with ½($hk0$), $h = k$ ($M_1$) and $h \neq k$ ($M_2$) –type half-order reflections. (b) [001] zone axis ED of a region exhibiting evidence of $\mathbf{q}_Z$ modulations (yellow window) and yellow arrows. The inset shows a magnified view of the framed area around the (-300) reflection (*Pnam* indexing, see main text). The circled reflection identifies the $\mathbf{q}_Z$ modulation. (c) Off-axis ED pattern of the same area as in (b), with enhanced excitation of (00 $l$+¼) reflections produced by $\mathbf{q}_Z$. The inset shows a magnified view of the framed area; $\mathbf{q}_Z$ reflections are arrowed.

We now decrease the thickness down to 17 nm (Figure 4). For this thickness we observed subtle–although significant–variations in phase composition among different suspended areas. The [001] ED pattern depicted in Figure 4a shows extended diffuse scattering along the <1-10>* direction featuring some discrete maxima, suggesting a quasi-continuum of long period modulations along $\Sigma(\zeta, \zeta, 0)$. This behavior is indeed coherent with the existence of incommensurate structures in PZO under pressure [52], and with first-principles calculations predicting the propensity of PZO to develop low-energy long-period modulations [16,53,54]. As a matter of fact, such kind of disorder is recurrently observed in pure [54-57] and doped PZO [58-60]. From this observation we may conclude that the AFE order does not condense abruptly, but as a progressive ordering of dipole lines across the thickness-induced transformation.

In addition to diffuse streaks, the pattern shown in Figure 4a also features clear $M_1$ and $M_2$-type super-lattice reflections at ½($hk0$), with both $h=k$ and $h \neq k$, respectively. The latter indicate the emergence of in-phase tilting, $c^+$. The [001] ED patterns shown in Figures 4b,c are obtained from a different region of the free sheet. In panel (b), with the sample perfectly aligned with the [001] zone axis, we identify super-lattice reflections with indices of the type (00 $l \pm$ ¼) and ($0k$ $l \pm$ ¼) coexisting with reflections generated from $\mathbf{q}_\Sigma$ = (¼, ¼, 0)$2\pi/a$) (see inset). In panel (c), with the pattern tilted a few degrees towards the [103] direction, we find even clearer signatures of this modulation along two mutually perpendicular directions. Strikingly, those reflections bring experimental evidence for the $\mathbf{q}_Z$ = (0, 0, ¼)$2\pi/a$ modulation, a defining feature of a theoretically predicted (although unreported) PZO ground state with *Pnam* symmetry, featuring a long wavelength antiferrodistortive mode combining in-phase and antiphase tilts, noted as $a$ + + - -,[25] and also observed in pure and doped $BiFeO_3$.[61-67] Further exploration of different zone axes provides additional evidence for the $\mathbf{q}_Z$ Figure S8).

Notably, these results indicate that the $c^+$ antiphase component may actually appear in two forms: either isolated, as in the *Pc* phase, accompanying an embryonic stage of the AFE

*Pbam* ($a^-a^-c^0$) ground state, or combined with the latter to generate a supertilting pattern in the *Pnam* phase ($a$ + + - -). This is not surprising since first-principles simulations indicate that selection among competing phases is essentially governed by combining the $a^-a^-c^0$ tilting with other phonon modes, which can be affected by local stresses [13,14]. Moreover, these results also support previous evidence on the bridging role of in-phase octahedral tilting in different scenarios such as thickness and compositionally induced phase evolution in epitaxial and ceramic PZO [23,49].

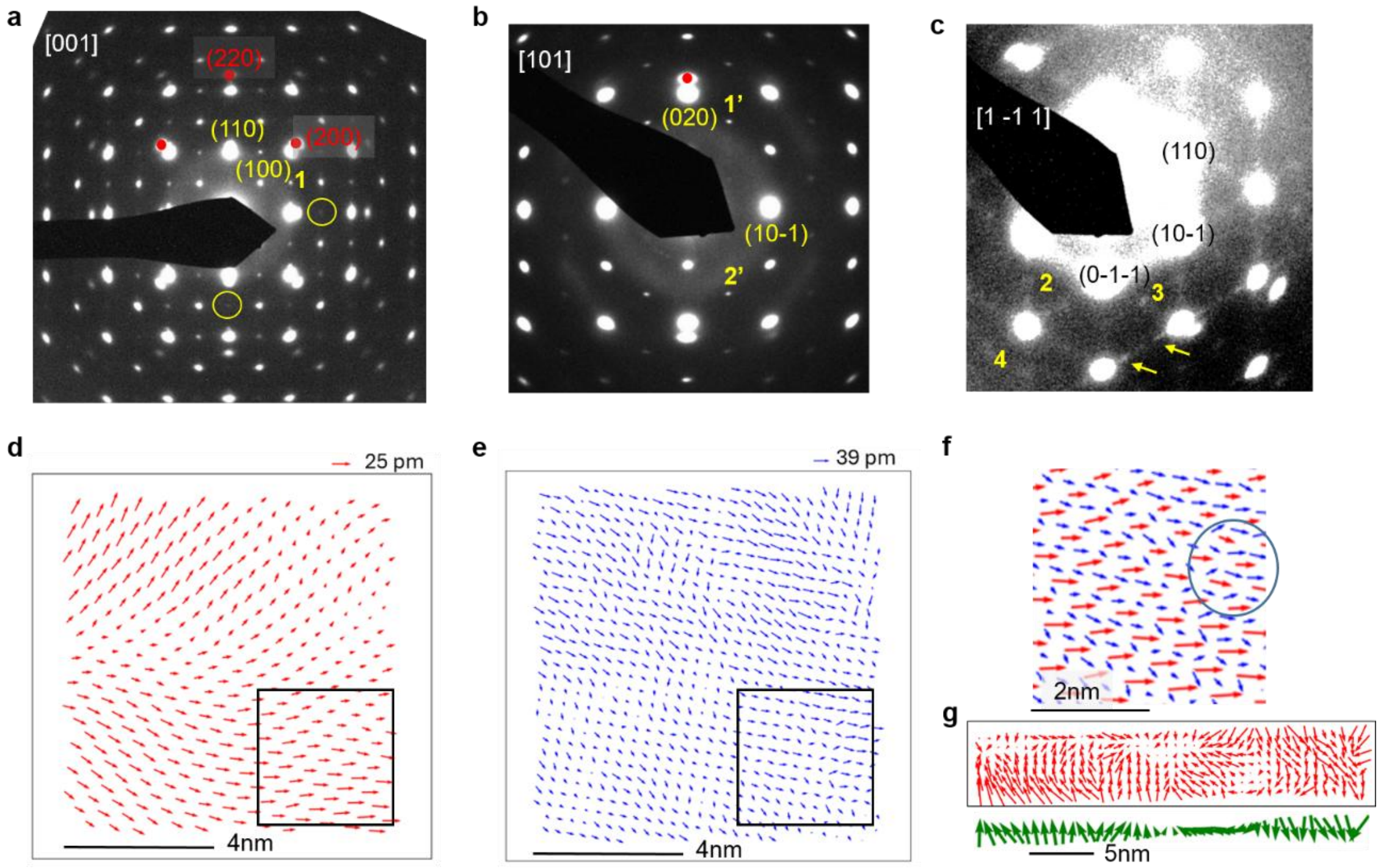

**Figure 5: Structure and polar texture of the 5 nm thick free sheet**. (a) [001] zone axis ED pattern. Yellow circles illustrate very weak intensity at the $M_1$ points ½(3 ±3 0). Half-order $M_2$-type reflections are exemplified by reflection labeled **1**: ½(3 -1 0). Red dots indicate $ZrO_2$ reflections. (b) [101] zone axis ED pattern. R-type reflections are exemplified by **1’**: ½(1 3 -1) and **2’**: ½(1 -3 -1). (c) [1-11] zone axis ED pattern. $M_2$-type reflections are exemplified by **2**: ½(-2 -3 -1), **3**: ½(1 -2 -3) and **4**: ½(-3 -5 -2); arrows point diffuse scattering extended along the three $<110>^*$ directions, eventually peaking up around ¼{*hkl*} positions. (d) and (e) depict the lead ($\delta_{Pb}$) and oxygen ($\delta_O$) displacement maps, respectively, from a selected ABF-STEM image. (f) Combined $\delta_{Pb}$ and oxygen $\delta_O$ displacement maps from the framed area in (d), (e). The circle identifies the R3c pattern within a partially disordered matrix. (g) Lead displacement map determined from a selected [100]-oriented cross-section HAADF-STEM image, illustrating a vortex like pattern. Green vectors in the bottom panel correspond to column averaged displacement vectors.

Figure 5a shows the [001] zone axis electron diffraction pattern corresponding to the 5 nm thick sample. Red dots mark reflections corresponding to tetragonal $ZrO_2$ islands which form during the first growth stages on the SAO layer (see Figure S9). At this thickness, besides fundamental *pseudo*cubic reflections the only PZO signatures are half-order reflections of the $M_2$ type, ½(*hk*0), $h \neq k$. In contrast with the 17 nm thick sample, $M_1$ reflections–½(*h* ±*h* 0) indicated by circles–are very weak. This suggests they are associated to the AFE order. On the other hand, R-type ½(*hk-h*) reflections, $h \neq k$, observed along the [101] zone axis, indicate the persistence of antiphase tilts in the absence of the AFE *Pbam* or *Pnam* phases (Figure 5b). These reflections can, therefore, be unambiguously attributed to the FE rhombohedral *R3c* polymorph. The occurrence of competing rhombohedral and monoclinic orders again recalls the phase boundary behavior observed in PZT solid solutions [45,68,69], and pinpoints the key role of symmetry degrees of freedom in the monoclinic state in facilitating the FE/AFE transition [70,71].

Along the [1-11] zone axis, diffuse $M_2$-type half-order reflections appear degenerated along the three, [0-1-1]*, [10-1]* and [110]* reciprocal lattice directions (Figure 5c), indicating an intimate mixing of $c^+$ nanoscale domains within the *pseudo*cubic scaffold. Moreover, the pattern clearly shows diffuse streaks along those directions, featuring intensity maxima around ¼(*hkl*) positions, suggesting that embryonic antipolar correlations already emerge at such small thicknesses. Altogether, these observations are consistent with previous evidence of the order-disorder character of the transition in PZO [14,19,20].

Analysis of $\delta_{Pb}$ and $\delta_O$ displacement maps in the 5 nm thick free sheets (Figures 5d,e), still show recognizable phase patterns albeit a higher misorientation spread of polar displacements than observed in the 36 nm thick sample (see Figure S10). This increased disorder is accompanied by an apparent decoupling between the polar and antiferrodistortive components. An example is shown in Figure 5f, where patterns exhibiting similarities with those corresponding to the *R3c* and *Pc* structures can be recognized (see also Figures 3e, S6, S7). In an attempt to provide a 3D perspective of this structure, Figure 5g shows a $\delta_{Pb}$ mapping obtained from a (100) oriented cross-section atomic image (Figure S11). The mapping draws a vortex-like pattern leaving up and down regions at each side of the image interconnected by a gradual rotation of the displacement vectors. The transition from up to down can be clearly appreciated in the column-averaged image shown in the bottom panel. The information provided by the two projections yields an approximate 3D picture in which the $a^-a^-a^-$ and $a^0a^0c^+$ tilting components determined by ED might be strongly decoupled from the polar displacements. Further work, including high resolution depth sectioning, as recently developed for the determination of polar textures in relaxors [51], will be needed to draw a precise 3D picture of such complex structures.

In comparison with epitaxial films, we observe that long-range AFE order is achieved at larger thicknesses. Firstly, whereas under epitaxial constraint the *Pbam* structure has been observed in compressively strained films as thin as 13 nm or in tensile strained films as thin as 9 nm, [32,33] in 36 nm thick free sheets the AFE order appears poorly developed within a polar nanoscale texture. Secondly, the transformation is progressive, rather than governed by critical thickness boundaries.[23] Remarkably, this progressive evolution is mediated by clear manifestations of the order-disorder character of the transformation. In this sense, it is interesting to note that epitaxial strain favors the FiE *Ima2* phase as a bridging state, sharing octahedral tilt system with the AFE *Pbam* structure ($a^-a^-c^0$) [18]. In the free sheets, instead, extended diffuse scattering indicates a continuum of states along the $\sum(\zeta, \zeta, 0)$ direction. This means that the sharp boundaries between FE, FiE and AFE phases formed under epitaxial strain are replaced by a continuum of FiE incommensurate states upon releasing the epitaxial constraint. Considering the subtlety of the PZO energy landscape [13,14], it is reasonable to think that the inhomogeneous stray strains inherent to the free sheets drive the system to visit additional local minima favoring phase coexistence and disorder.

## Conclusion

To conclude, this work disentangles the intriguing size-induced AFE-to-FE transformation in PZO free sheets. In contrast with epitaxial films—where strain is governed by misfit relaxation—free sheets experience a continuous variation in surface tension in the absence of substrate constraints. Crucially, this difference in boundary conditions establishes a new paradigm for size-induced transitions in antiferroelectric films, whereby the AFE order is progressively diluted into a multicomponent polar texture. The observed behavior is reminiscent of the morphotropic phase boundary in PZT, highlighting the role of nanoscale phase mixing, the emergence of in-phase octahedral tilting, and coexistence of competing monoclinic and rhombohedral FE orders in mediating the polar-antipolar transition. Moreover, this work identifies a transient AFE state with *Pnam* symmetry, which was previously predicted theoretically yet remained unobserved in PZO. These results provide fundamental insight into size-dependent phase transformations in PZO free sheets, with implications for future energy and neuromorphic memory technologies on flexible platforms.

## Methods

*Film growth:* PZO and $Sr_3Al_2O_6$ (SAO) films were grown on (001)-$SrTiO_3$ (STO) substrates by pulsed laser deposition. Epitaxially strained 5 nm thick SAO films were grown at a fluence of 1.8 J $cm^{-2}$ at 750 °C in an oxygen partial pressure of 1 mTorr using a 1 Hz frequency. PZO epitaxial films with thicknesses of 75, 36, 21, 17, 10 and 5 nm were grown on the SAO sacrificial layers at a fluence of 1.5 J $cm^{-2}$ at 450 °C in an oxygen partial pressure of 100 mTorr using a 3 Hz frequency. The as-grown films were then cooled down at a rate of 10°C/min in an oxygen partial pressure of 100 Torr. After growth, the epitaxial stack was attached to a polydimethylsiloxane (PDMS) polymer support from the film side. By selectively dissolving the SAO layer in water, the PZO layers were detached from the substrate and transferred rigid Pt-coated Si substrates for SNOM and SS-PFM measurements, or holey $SiN_x$ grids for electron diffraction and imaging. This step is followed by annealing in an oxygen partial pressure of 100 Torr at 270°C for 4 hours to avoid deleterious incorporation of residual hydrogen into the lattice [72].

*X-Ray Diffraction*: XRD patterns were acquired in a Panalytical X’pert Pro diffractometer using Cu-K$\alpha_1$ radiation, $\lambda$ = 1.540598 Å), using a hybrid 2-bounce primary monochromator on the incident beam side, and a PIXcel line detector.

*Switching Spectroscopy in Piezoresponse Force Microscopy:* SS-PFM was performed using an Asylum Research MFP-3d AFM (Oxford instruments) in dual AC resonance tracking (DART) mode. SS-PFM loops were measured with a pulsed triangular wave at a frequency of 0.1 Hz, with the time-period of ON and OFF stage equal to 0.14 seconds. The whole wave is superimposed with an AC wave of 0.7 V to measure the piezoresponse.

*Scattering Scanning Near Field Optical Microscopy measurements:* s-SNOM were performed with a neaSCOPE system equipped with a tunable OPO (570 – 7200 $cm^{-1}$, resolution 4 $cm^{-1}$). A pseudo-heterodyne interferometric detection scheme is used for background signal suppression.

*SNOM Signal Modelling:* Finite Dipole and Finite Element models. We use the finite dipole model and calculate the effective multilayer reflection coefficient $\bar{\beta}$ given by:

$$\bar{\beta} = \frac{\int_0^{\infty} \beta(q) q e^{-2qz_a} dq}{\int_0^{\infty} q e^{-2qz_a} dq}$$

where $\beta(q)$ is the multilayer reflection coefficient, q is the in-plane momentum and $z_a = H(t) + a$, where $H(t)$ is the tip-sample distance and $a$ describes the height of the effective charge above the tip apex in the FDM [73-75].

*Electron diffraction*: ED was carried out in a Jeol-1210 operated at 120 kV, using a double tilt Gatan holder: X = ±60 degree and Y = ±30 degree, allowing the exploration of large volumes in reciprocal space, and a FEI Tecnai G2 F20 HR(S)TEM operated at 200 kV, electron microscopes. ED patterns correspond to intensity cuts at levels comprised between 10-20% of the maximum intensity to emphasize weak structural fingerprints. Kinematical simulations of electron diffraction patterns were performed using the jems package [76].

*Scanning Transmission Electron Microscopy:* Atomic-resolution STEM annular bright field (ABF) and high angle annular dark field (HAADF) images were acquired using a double-aberration corrected Thermo Fisher Scientific Spectra 300 STEM and a probe-corrected Thermo Fisher Scientific Titan Low Base 60–300, both equipped with CEOS aberration correctors and operated at 300 kV. Images were acquired using drift corrected frame integration (DCFI) to eliminate drift effects, averaged and subsequently denoised using Wiener filters from HREM Research Inc. Unless stated otherwise, experiments were carried on planar view samples in order to preserve sample integrity and the 2D character of the free sheets. To obtain the atomic positions of the atoms in STEM images, atomap library was used [77], that utilizes fitting of 2D gaussian curves to accurately position the atoms. The Temul toolkit was used to plot the polarization maps: Pb displacements were calculated from the barycenter of the nearest four Zr atoms, and O displacements were calculated from the center of the two nearest Zr atoms and, therefore, relative to the untilted configuration.[78]

Simulations ABF images of the monoclinic *Pc* and rhombohedral *R3c* phases were carried out using the abTEM toolkit [79], with an accelerating voltage of 300 kV, convergence semiangle of 19.5 mrad, and collection angles for annular bright field images of 12-20 mrad, to match the experimental conditions. Crystal structure models were drawn using VESTA [80].

Sample preparation: Samples for STEM were transferred onto $SiN_x$ holey grids (hole diameters of 0.5, 1 and 5 µm) for planar view observation. A Thermo Fisher Scientific Helios 5 UX Focused Ion Beam was employed for the preparation of a cross-section sample from a 5 mn thick PZO free sheet.

*Density functional theory calculations:* We run DFT calculations using the framework and parameters reported in Ref. [18]: We use the Vienna Ab-initio Simulation Package (VASP) [81,82] to optimize the structure of the $PbZrO_3$ phases. We employ the revised version for solids of the Perdew, Burke and Ernzerhof implementation of the generalized gradient approximation (PBEsol) [83] for the exchange-correlation functional. The ionic cores are treated within the plane augmented wave (PAW) [84], and we treat explicitly the following electronic orbitals: 5d, 6s, and 6p for Pb; 4s, 4p, 4d and 5s for Zr; and 2s and 2p for O. The electronic wave functions are represented in a plane-wave basis with a cut off of 500 eV. The electronic Brillouin zone (BZ) integrals are performed using Monkhorst-Pack [85] k-point meshes of $5 \times 5 \times 5$, $8 \times 4 \times 6$ and $8 \times 8 \times 8$ for the FiE, AFE, and FE phases, respectively. We allowed the structures to relax until forces became smaller than 0.001 eV $Å^{-1}$ and stresses became smaller than 0.01 kBar. We compute the phonon spectra using the direct supercell approach implemented in the PHONOPY package [86]. The following supercell sizes with respect to their respective primitive cells were employed: $2 \times 2 \times 2$, $2 \times 1 \times 2$ and $3 \times 3 \times 3$ for the FiE, AFE and FE, phases. We consider the non-analytical contribution to the phonons in all the calculations [87].

## Acknowledgements

ICMAB is funded the Severo Ochoa Centres of Excellence Program, funded by the Spanish Research Agency (AEI, CEX2023–001263-S). ICN2 is supported by the Severo Ochoa program from Spanish MCIN / AEI (Grant No. CEX2021-001214-S. U.S., G.C., J.S., D.P., F.S. acknowledge financial support from Grant No. PID2019-108573GB-C21 (FOx-Me) funded by the Spanish Ministry of Science and Innovation through MCIN/AEI/10.13039/501100011033, and European Union’s Horizon 2020 research and innovation programme under Grant Agreement No. 964931 (TSAR). D.P. acknowledges the “Ramon y Cajal” Senior Research Fellowship (RYC-2023-044643-I) from the Spanish Ministry of Science, Innovation and Universities, the “Consolidación Investigadora” grant CNS2024-154522 and grant PID2022-140589NB-I00 funded by MCIN/AEI/10.13039/501100011033. F.S. acknowledges the use of instrumentation as well as the technical advice provided by the Joint Electron Microscopy Center at ALBA (JEMCA) and funding from IU16-014206 (METCAM-FIB) to ICN2 by the European Union through the European Regional Development Fund (ERDF), with the support of the Ministry of Research and Universities, and Generalitat de Catalunya; and financial support from grant PID2024-159457OB-C22 funded by MCIN/AEI/10.13039/501100011033. A.K.O. acknowledges funding from the French Research Agency (ANR JCJC, PerOMem, ANR-25-CE09-1353-01). This work was also co-funded by the European Union (ERC, DYNAMHEAT, No. 101077402). H.A. acknowledges support by the Luxembourg National Research Fund through grant C23/MS/17909853/BUBBLACED.C.M. acknowledges financial support from grant PID2023–147211OB-C22 funded by MCIN/AEI/10.13039/501100011033, and Regional Gobierno de Aragón through project No. E13_23R, including FEDER funding. The authors also acknowledge the use of instrumentation as well as the technical advice provided by the National Facility ELECMI ICTS, node Laboratorio de Microscopias Avanzadas (LMA) at Universidad de Zaragoza.

# Supplemental information

# Size-Induced Phase-Boundary in Lead Zirconate Free-Sheets

Umair Saeed*, Yousra Mazloum, David Pesquera, Kumara Cordero-Edwards, Kapil Gupta, Bernat Mundet, César Magén, Hugo Aramberri, Jorge Íñiguez-González, Guillaume F. Nataf, Vinh Ta-Phuoc, Judith Oró, Belén Ballesteros, Jessica Padilla, Jose Santiso, Gustau Catalan, Anna K. Ott*, Felip Sandiumenge*

# Supplemental Note S1

Below ~505 K bulk PZO is orthorhombic (*Pbam*) and combines $a^-a^-c^0$ octahedral tilts (in Glazer’s notation [1]) with antiparallel lead displacements following an up-up-down-down pattern with modulation vector $\mathbf{q}_\Sigma = (¼, ¼, 0)2\pi/a$ [2,3]. However, its structural behavior is complex in nature. First-principles calculations reveal essential aspects to the understanding of the phase boundary behavior observed in this work that can be summarized as follows: (i) The interplay between octahedral rotations with other phonon distortions promotes a complex energy landscape with several competing phases, favoring transient states between them and phase mixing [4,5]. (ii) Such competing states can be generated by adding tilting components to the $a^-a^-c^0$ ground state pattern: (1) an antiphase component along $c$ yields the FE phase with *R3c* symmetry and $a^-a^-c^-$ tilts, and (2) adding an in-phase tilt along $c$ results in an AFE polymorph with *Pnam* symmetry and an $a^-a^-c^+$ octahedral pattern [4]. (iii) Both polymorphs are close in energy and connected by low energy paths [5]. A similar *Pnam* polymorph featuring a long wavelength antiferrodistortive mode combining in-phase and antiphase tilts (*a* + + - -) has been proposed as possible ground state of PZO [6]. This phase includes an additional modulation vector $\mathbf{q}_Z = (0, 0, ¼)2\pi/a$ quadrupling the pseudocubic $c$-axis. (iv) Besides AFE and FE phases, low energy FiE states with modulations longer than $\mathbf{q}_\Sigma$,[5,7,8] as well as a ferrielectric (FiE) ground state candidate,[9] have also been reported. (v) There is theoretical evidence (compatible with experimental findings) suggesting that transitions in PZO might be better described by order-disorder rather than by a displacive mechanism [5,10,11]. Moreover, although not captured by first-principles calculations, the isolated in-phase component $c^+$ has been identified as a size-induced transient monoclinic state in epitaxial films [12].

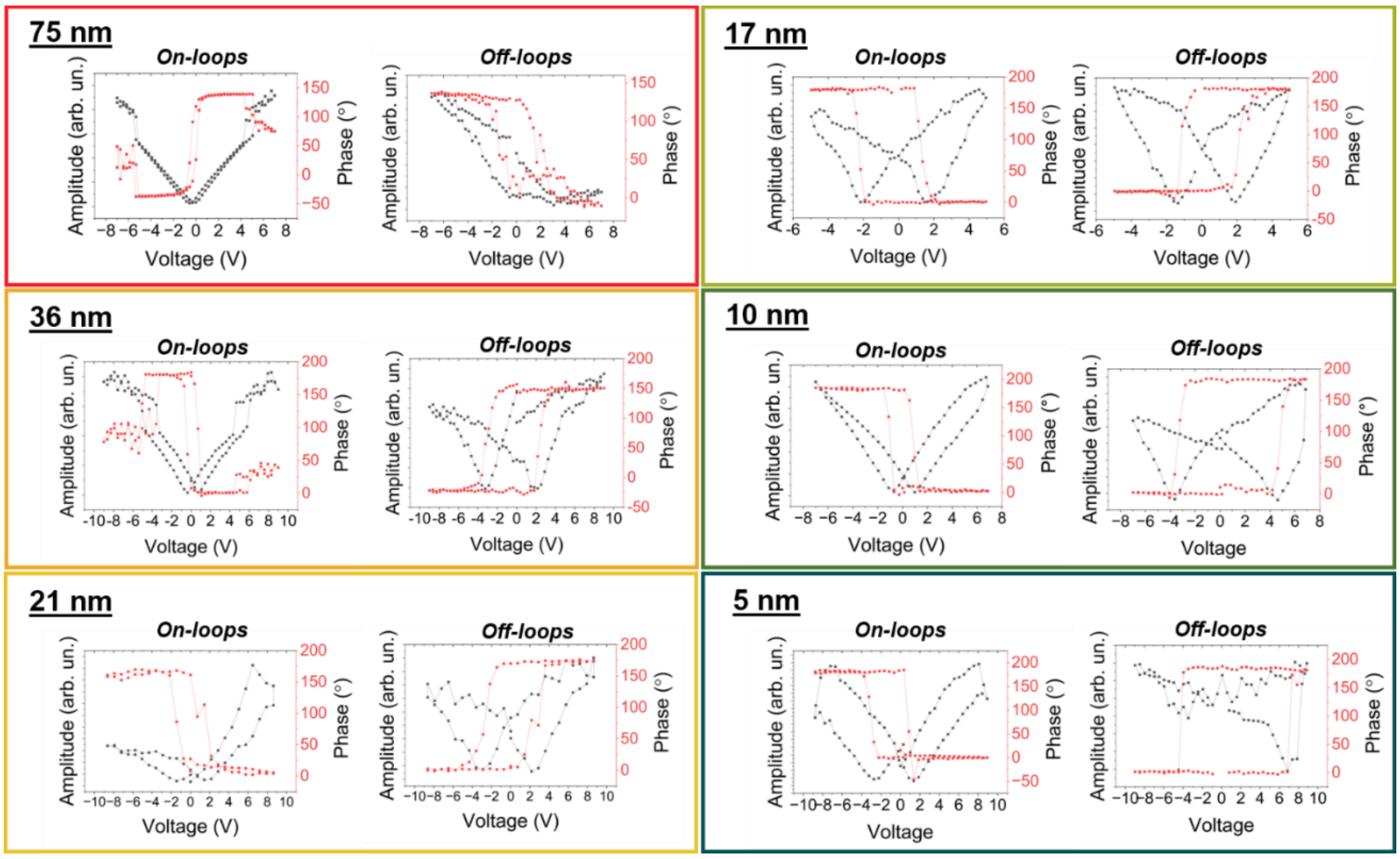

**Figure S1: Switching Spectroscopy in Piezoresponse Force Microscopy (SS-PFM)**. On- and Off-loops for PZO free-sheets of different thicknesses. 75 and 36 nm thick free-sheets show a jump in piezoresponse corresponding to the antiferro- to ferroelectric transition, while thinner membranes do not show such behavior.

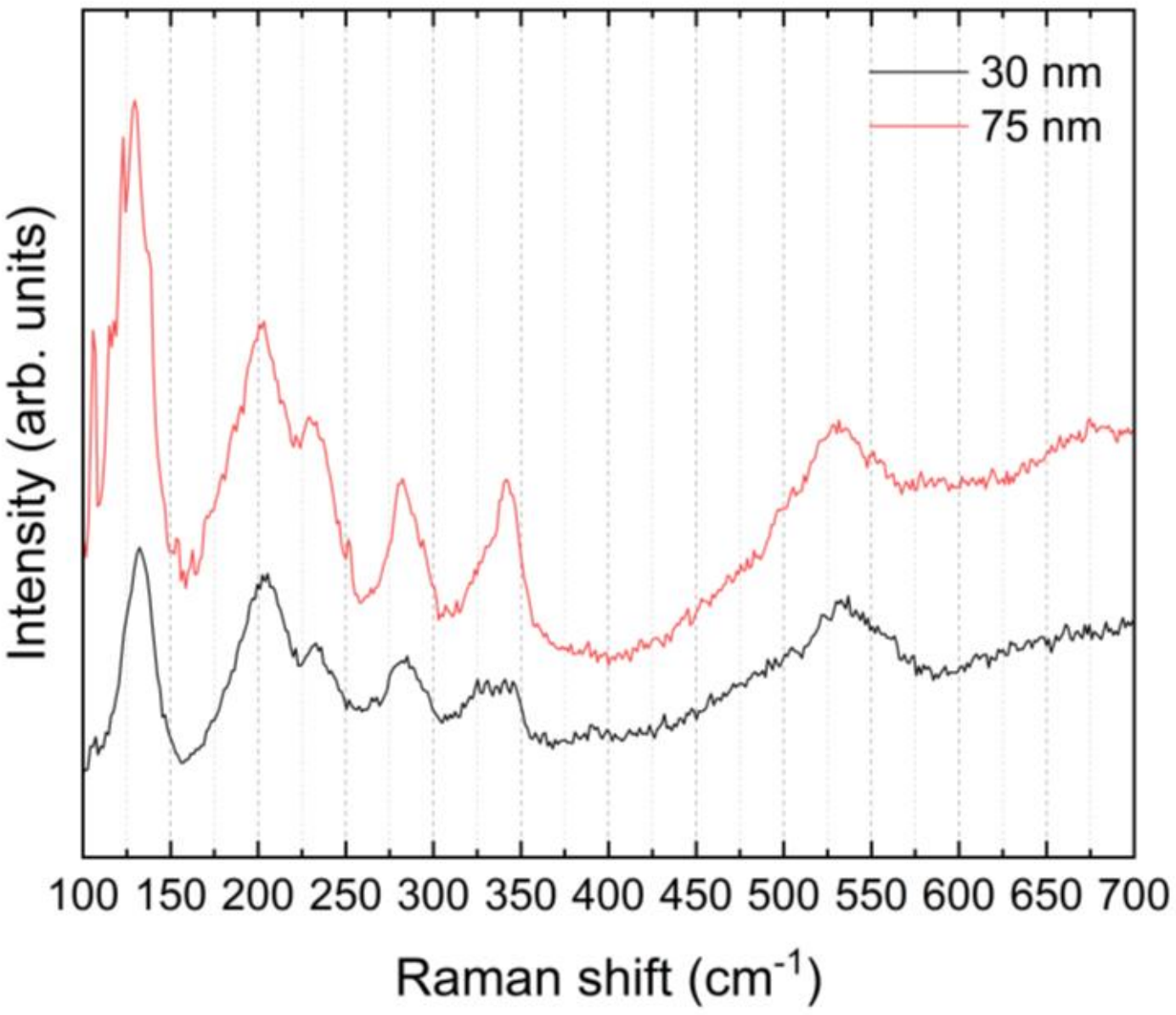

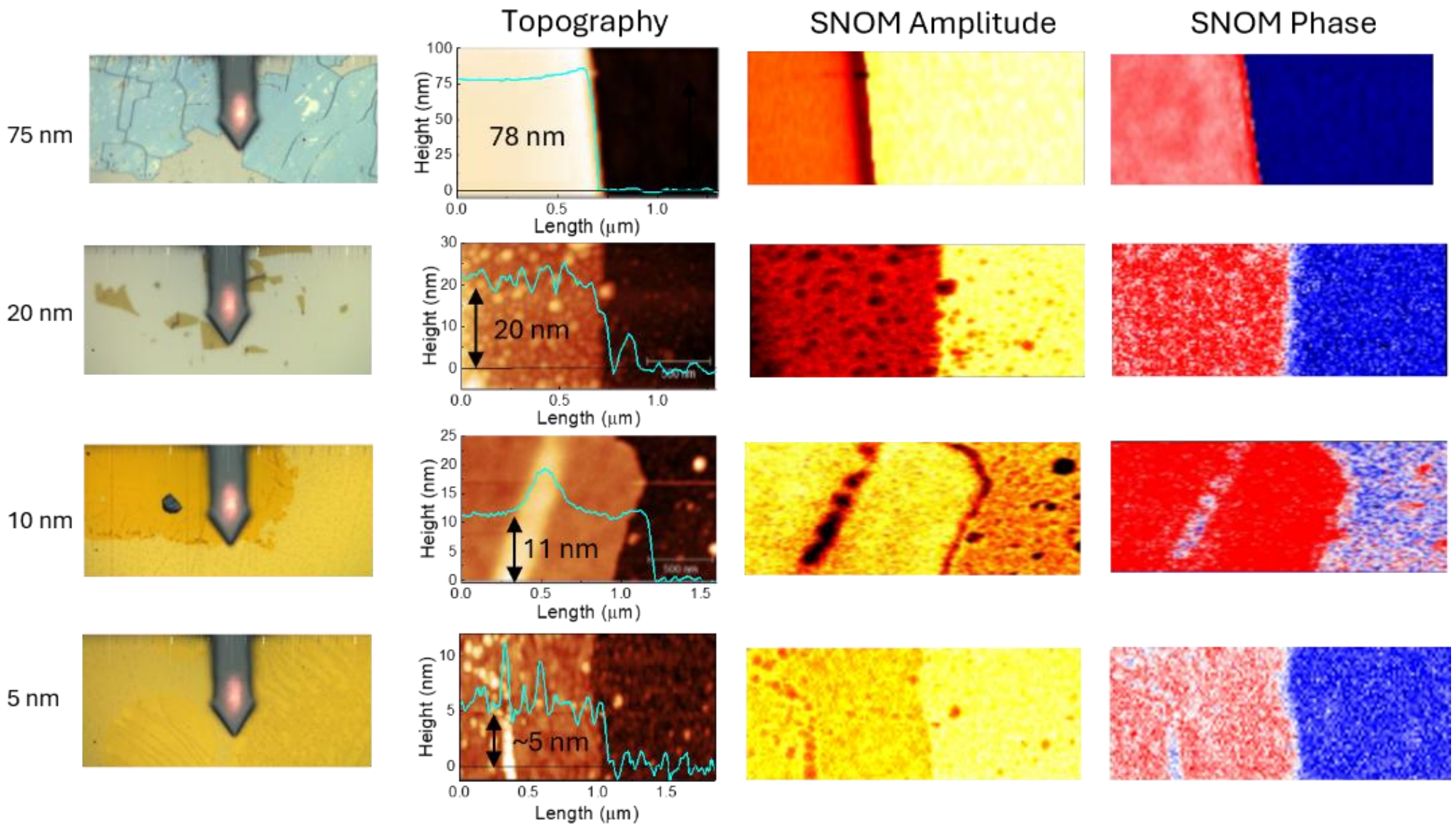

**Figure S2: Raman spectra and s-SNOM imaging results.** Top panel: Raman spectra of 75 nm and ~30 nm thick free-sheets. Bottom panel: Optical image, topography with height profile, and corresponding SNOM amplitude and phase maps at 650 $cm^{-1}$ for ~75 (top row), ~20, ~10 and ~5 nm (bottom row) PZO membranes on $Si/SiO_2/Ti/Metal$ substrates.

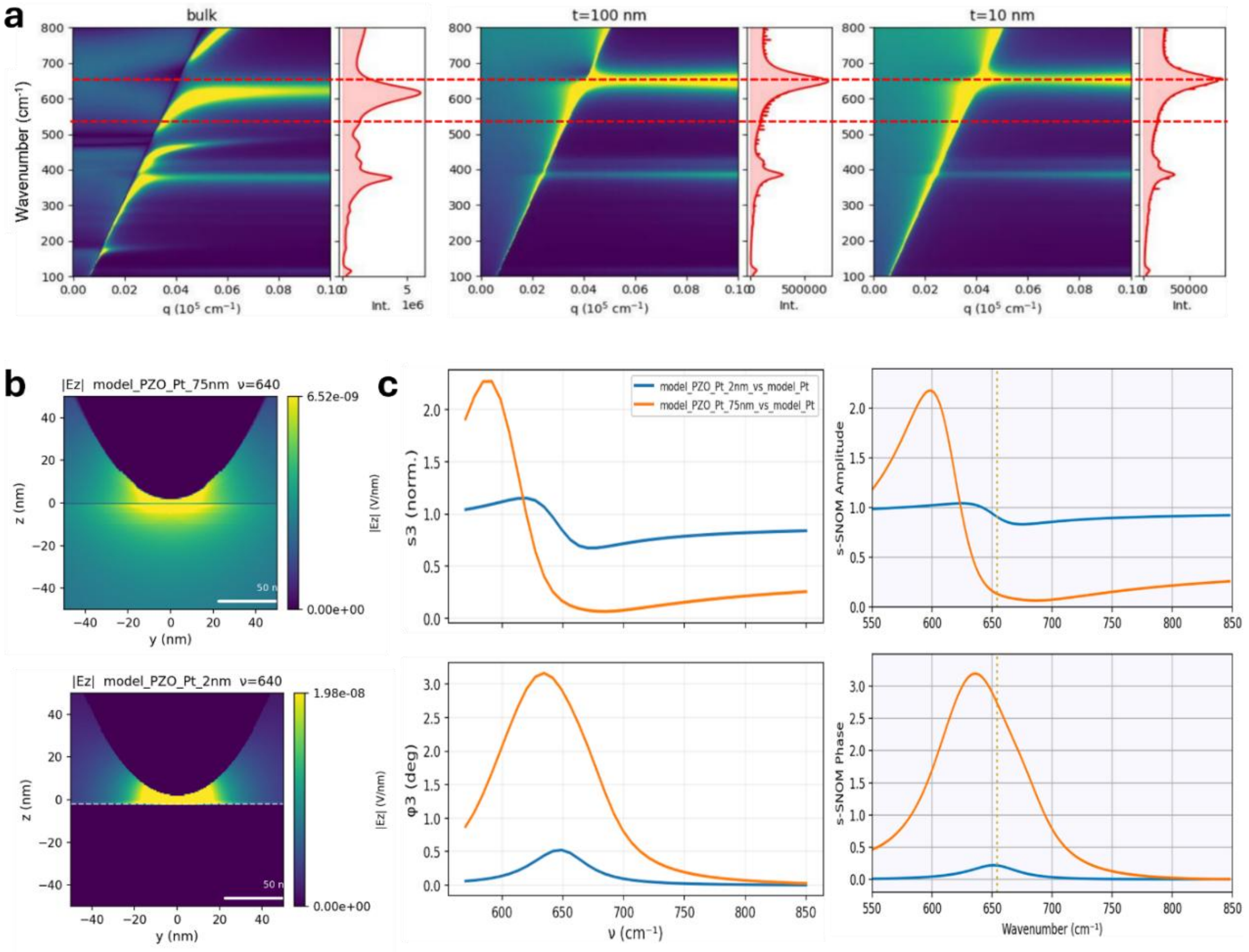

**Figure S3: SNOM signal modeling.** (a) Calculated imaginary part of the complex multilayer reflection coefficient, $\beta(q)$, (color maps) and corresponding SNOM spectra for bulk, 100 nm and 10 nm thick PZO on Si/$SiO_2$/metal substrate. The red dashed lines show the position of the LO mode at ~650 $cm^{-1}$ and the transverse optical (TO) mode around 538 $cm^{-1}$, indicating the boundaries of the Reststrahlen band, where the optical permittivity is negative. The surface phonon polariton branch within these boundaries is well visible for bulk PZO. It starts to shift towards higher wavenumbers with decreasing membrane thickness, whereas it has fully reached the LO phonon mode at ~650 $cm^{-1}$ for the 10 nm thick membrane and becomes a non-propagating epsilon-near-zero mode resulting in a SNOM signal enhancement. (b) Finite elements model (FEM) simulations of the electric field near the apex of the s-SNOM tip. (c) Comparison of s-SNOM amplitude and phase for a 75 nm and a 2 nm thick membrane obtained from FEM (left) and finite dipole (FDM) (right) models. These results make visible that in s-SNOM we probe the out-of-plane direction and that the FDM and FEM give the same results for s-SNOM amplitude and phase, validating our FDM model.

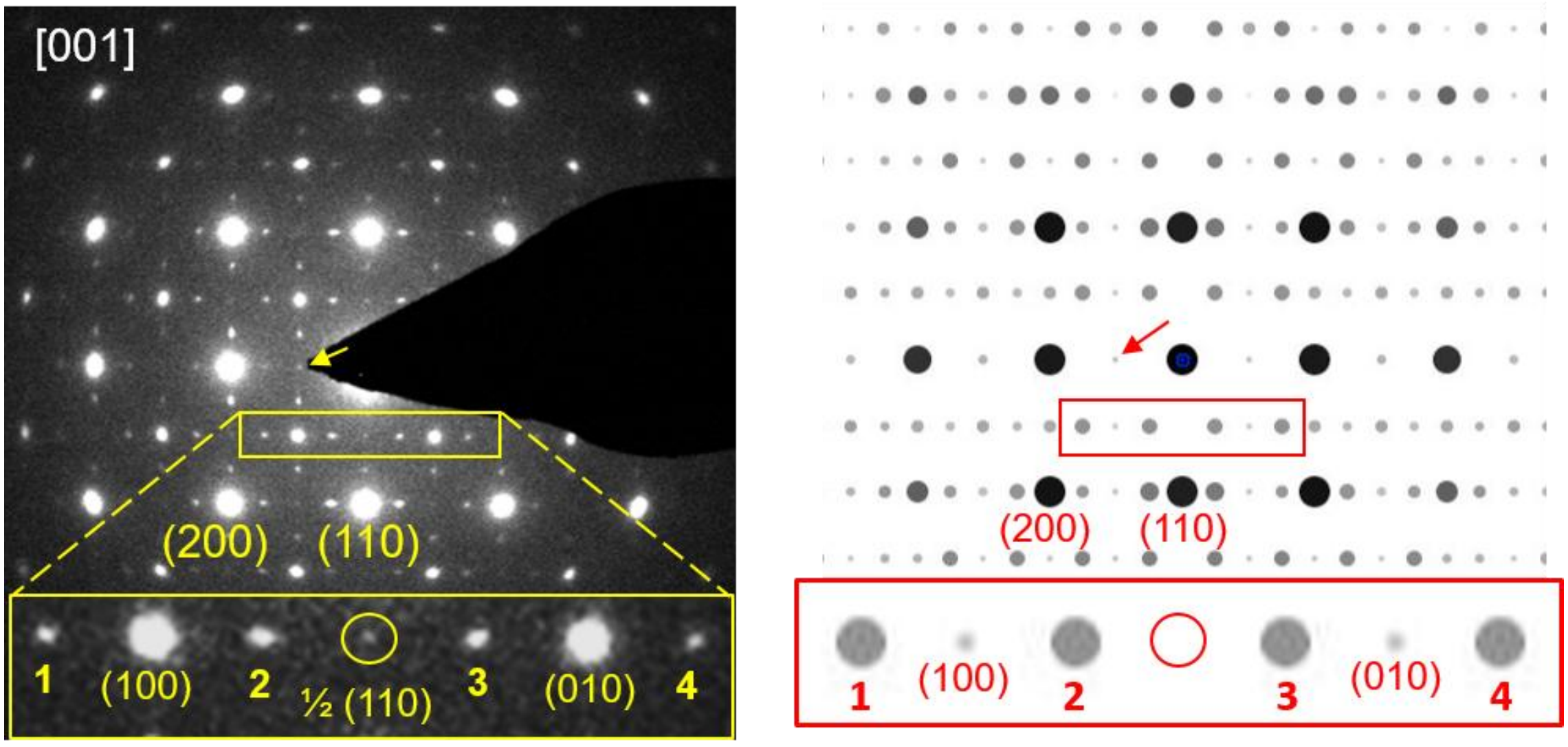

**Figure S4: Analysis of the [001] zone axis ED pattern corresponding to the 36 nm thick free-sheet.** The experimental pattern, shown in the left panel, exhibits ¼($hk0$) weak super-lattice reflections, characteristic of the *Pbam* structure, as described in the main text (Figure 3). Note that super-lattice reflections occur along two perpendicular due to the occurrence of 90 degree domains. The bottom inset is a magnified view of the boxed region, including super-lattice reflections **1**: ¼(5 -1 0) , **2**: ¼(3 1 0), **3**: ¼(1 3 0), and **4**: ¼(-1 5 0), and the half order ½(110) one. A kinematical simulation of the same reciprocal space area, based on structural data from Ref. [3], is shown in the right panel. Comparing the theoretical amplitudes ($A_i$) of those reflections with their experimental intensities, one observes a strong discrepancy. The amplitude of the super-lattice reflections $A_{1\text{-}4} \approx 1.73$ is almost one order of magnitude higher than those corresponding to the main reflections, $A_{(100),(010)} = 0.24$, indicating that the $\mathbf{q}_{\Sigma}$ modulation occupies only a small fraction of the sample volume. Careful inspection of the pattern shows that some ¼($hk0$) reflections are elongated in the $<110>^*$ directions. Moreover, diffuse scattering around fundamental reflections, particularly recognizable at higher order reflections by an elliptic shape, is also apparent. Altogether, these results suggest a poor development of the AFE order within a partially disordered host matrix composed by presumably highly strained polymorphs matching the common *pseudo*cubic scaffolding.

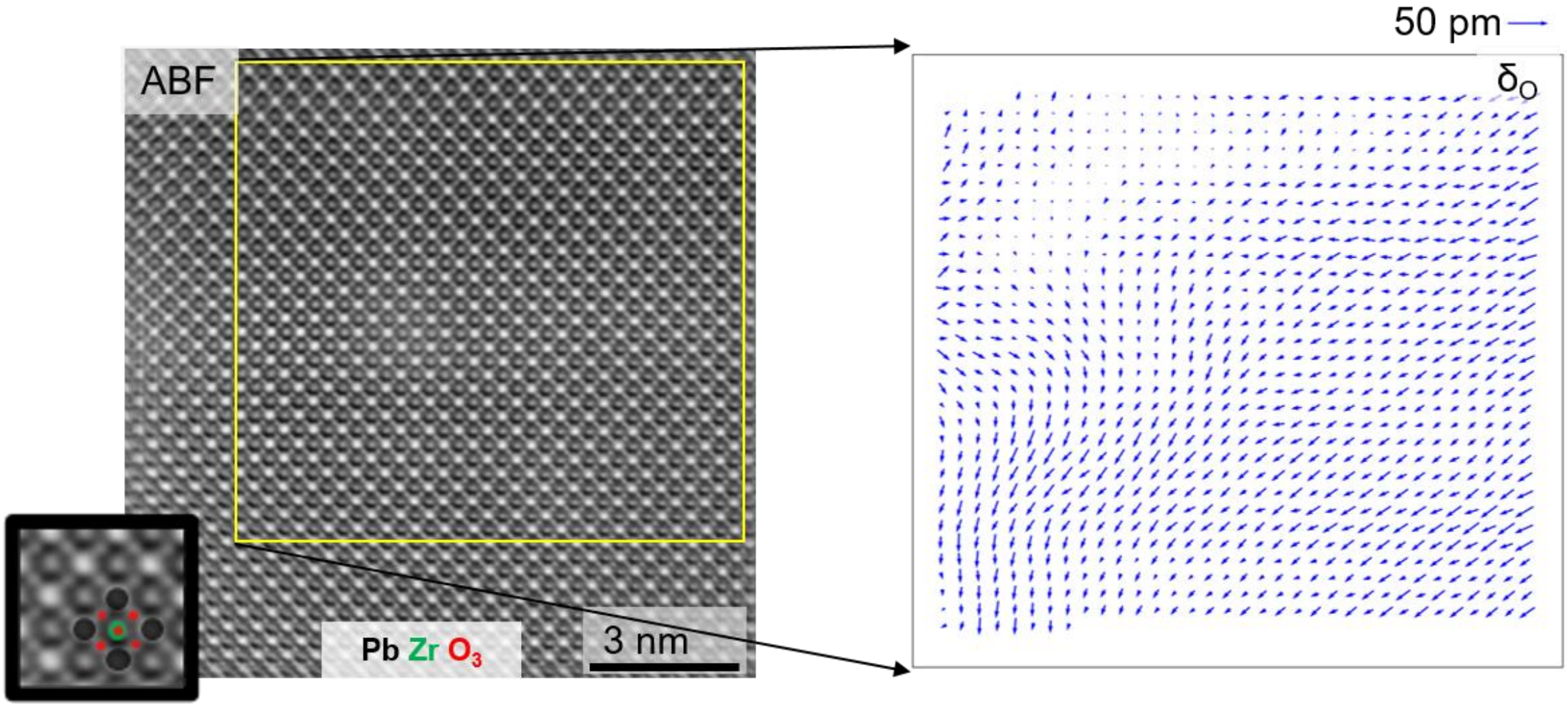

**Figure S5:** Inverted ABF source image of the 36 nm thick free-sheet. The area employed for analysis is marked by a yellow square. The inset identifies the composition of atomic columns. The panel on the right-hand side shows the corresponding oxygen atom displacement map, $\delta_O$.

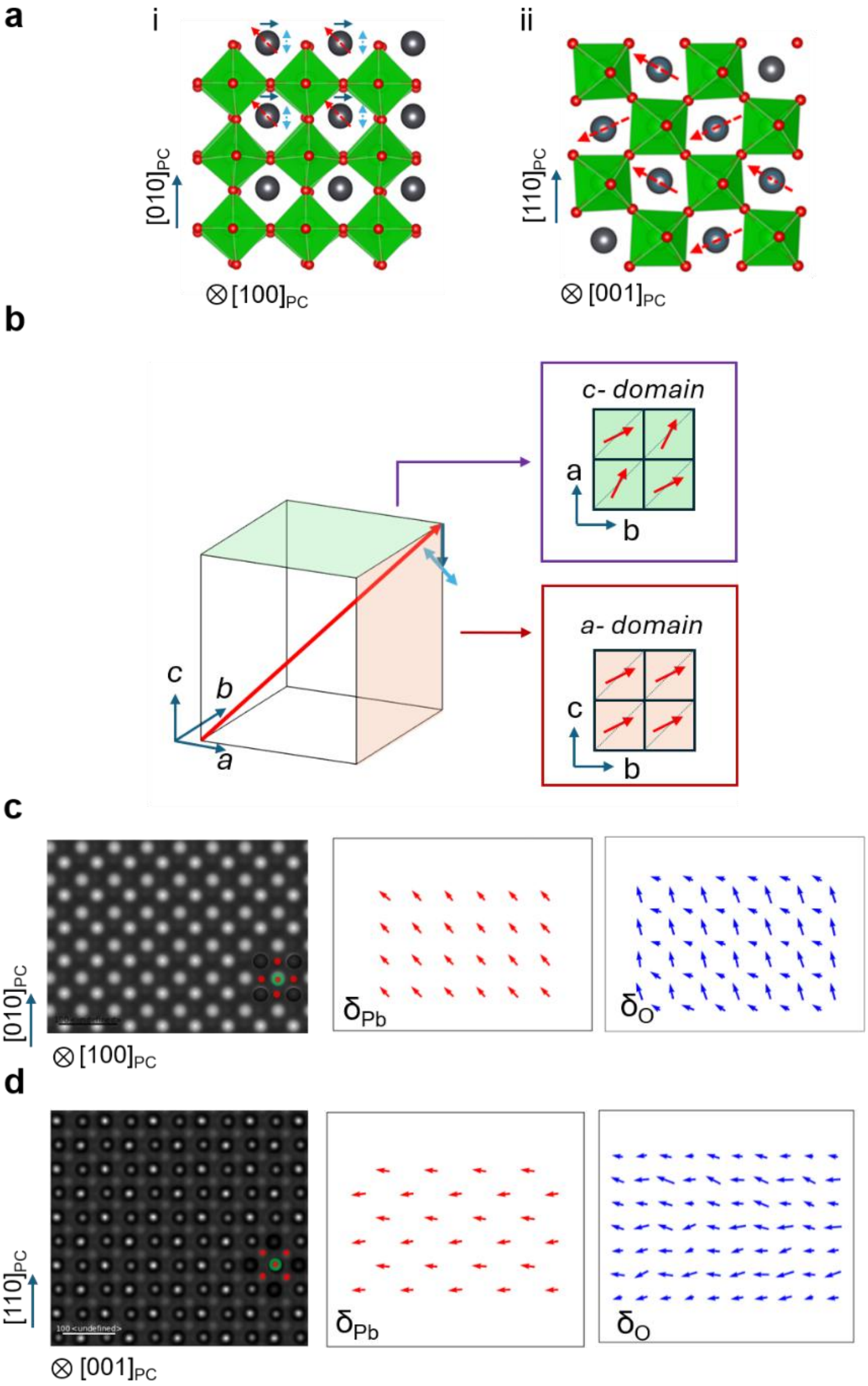

**Figure S6: Determination of projected displacement patterns in the monoclinic *Pc* phase.** (a) Crystal structure of the *Pc* phase projected along the [100] (i) and [001] (ii) directions; (b) Left panel: the monoclinic structure consists of Pb dipoles with a major polarization pointing along the [111] direction (red arrows) and a small tilt of this polarization along the [00-1] direction, towards the *a-b* plane (dark blue arrows). This displacement is superimposed with a small anti-parallel modulation in the <110> directions (light blue arrows). Right panel: corresponding 2D projections on the (001) and (100) planes. Due to the small antiparallel modulation, the *c*-domains exhibit a zig zag pattern of Pb displacements, whereas *a*-domains exhibit parallel dipoles albeit tilted away from the [110] direction (drawn as faint dotted line). The magnitudes of displacements are exaggerated. (c,d) ABF image simulations of the *Pc* phase projected along the (c) [100] and (d) [001] zone axes, along with corresponding Pb (red) and O (blue) displacement mappings.

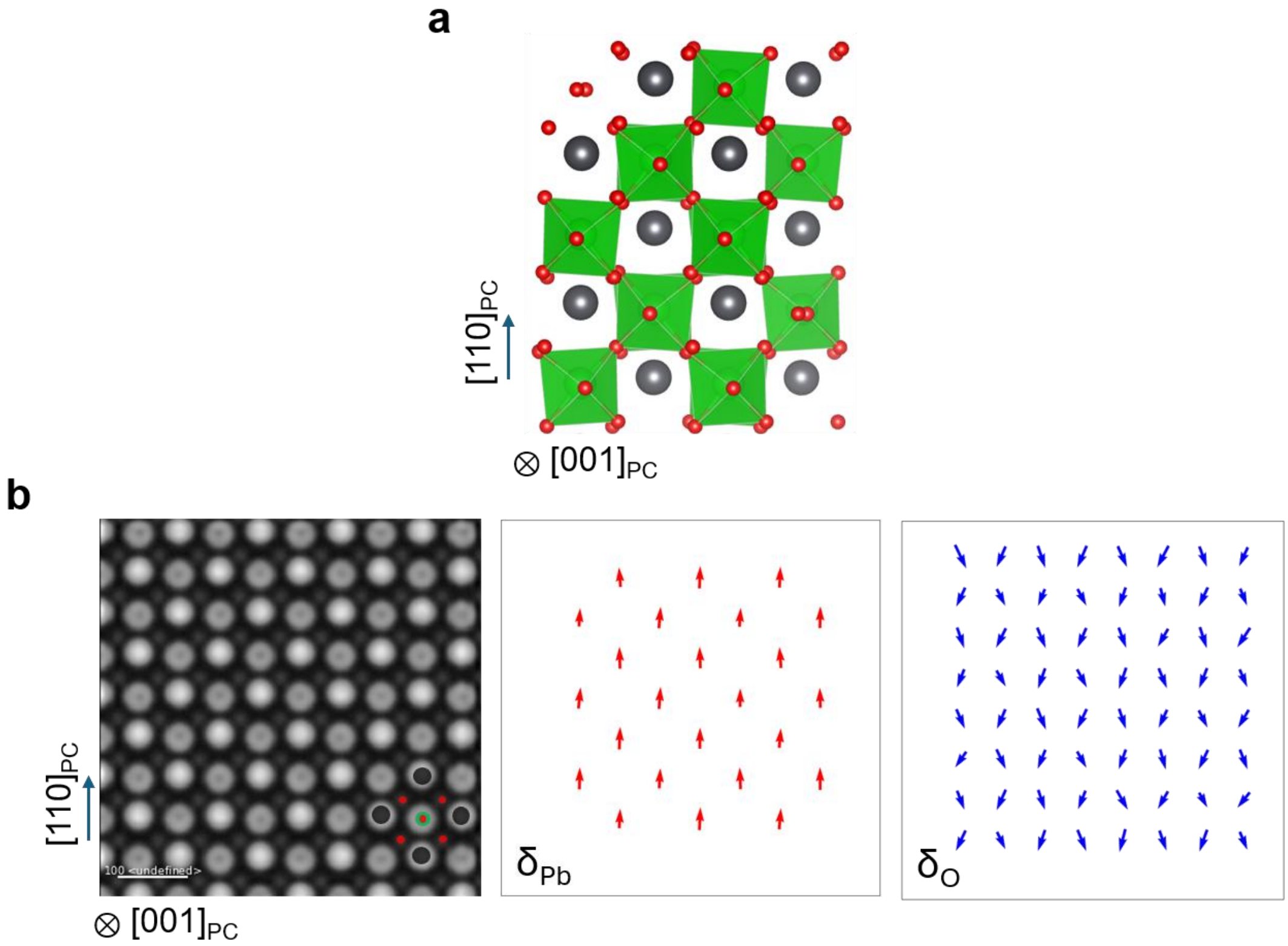

**Figure S7:** (a) Crystal structure of the *R3c* phase. The three zone axis for the *R3c* phase are symmetrically equivalent. The polar direction is [111]. Therefore, projections along any of the three *pseudo*cubic axes will show a polarization component pointing along <110>. (b) ABF image simulation of the *R3c* phase viewed along the <001> zone axis, along with corresponding Pb (red) and O (blue) displacement mappings.

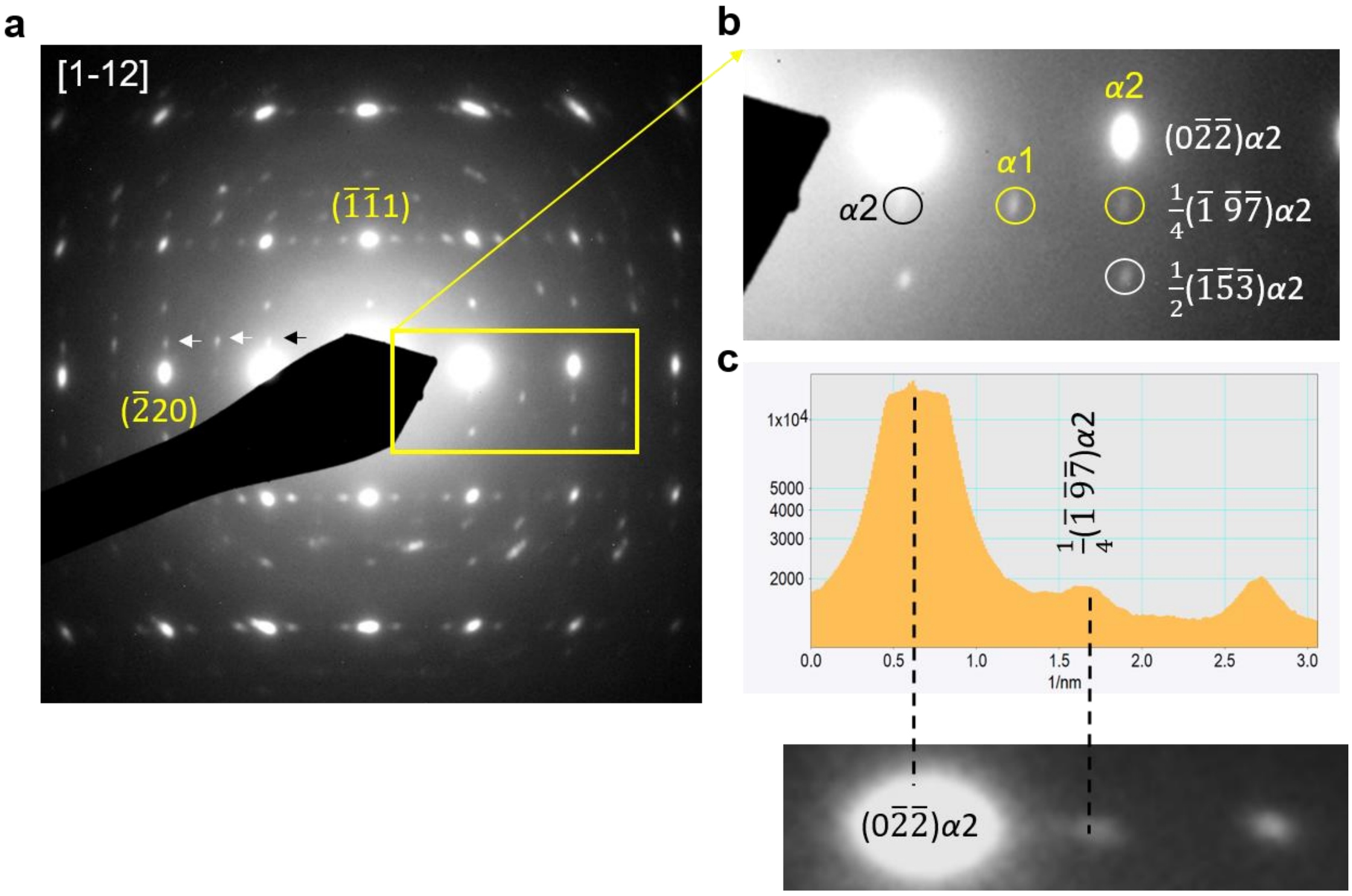

**Figure S8: Analysis of the [1-12]-*Pbam* zone axis electron diffraction pattern of the 17 nm thick free-sheet.** The analysis of the [1-12] zone axis provides deep insights into the complex phase mixing in this sample, particularly on the occurrence of the *Pnam* structure. (a) This zone axis is composed by the combination of the [1-12] and [112] *Pbam* with the [211] and [2-11] *Pnam* zone axes, as indexed in panel (b). Arrows on the left side indicate additional super-lattice reflections at ¼(*hkl*) positions exclusive of the *Pnam* structure. (b) Enlarged view of the reciprocal space area marked by the yellow window in (a). Reflections corresponding to the [211] and [2-11] *Pnam* zone axes are labelled as $\alpha 1$ and $\alpha 2$, respectively. This combination of zone axes results from the occurrence of [001]-90 degree domains in both phases. (c) Vertical intensity profile (log scale) through the (0-2-2) $\alpha 2$ reflection in (b). The figure illustrates the strong diffuse scattering perpendicular to the **g** vector at each side of a narrow maximum. This intensity distribution around the fundamental reflections of the *pseu*docubic scaffold is attributed to adaptive strains and polar partial disorder arising from the lattice matching between four 90 degree *Pbam* and *Pnam* domains and the *R3c* phase (see also main text).

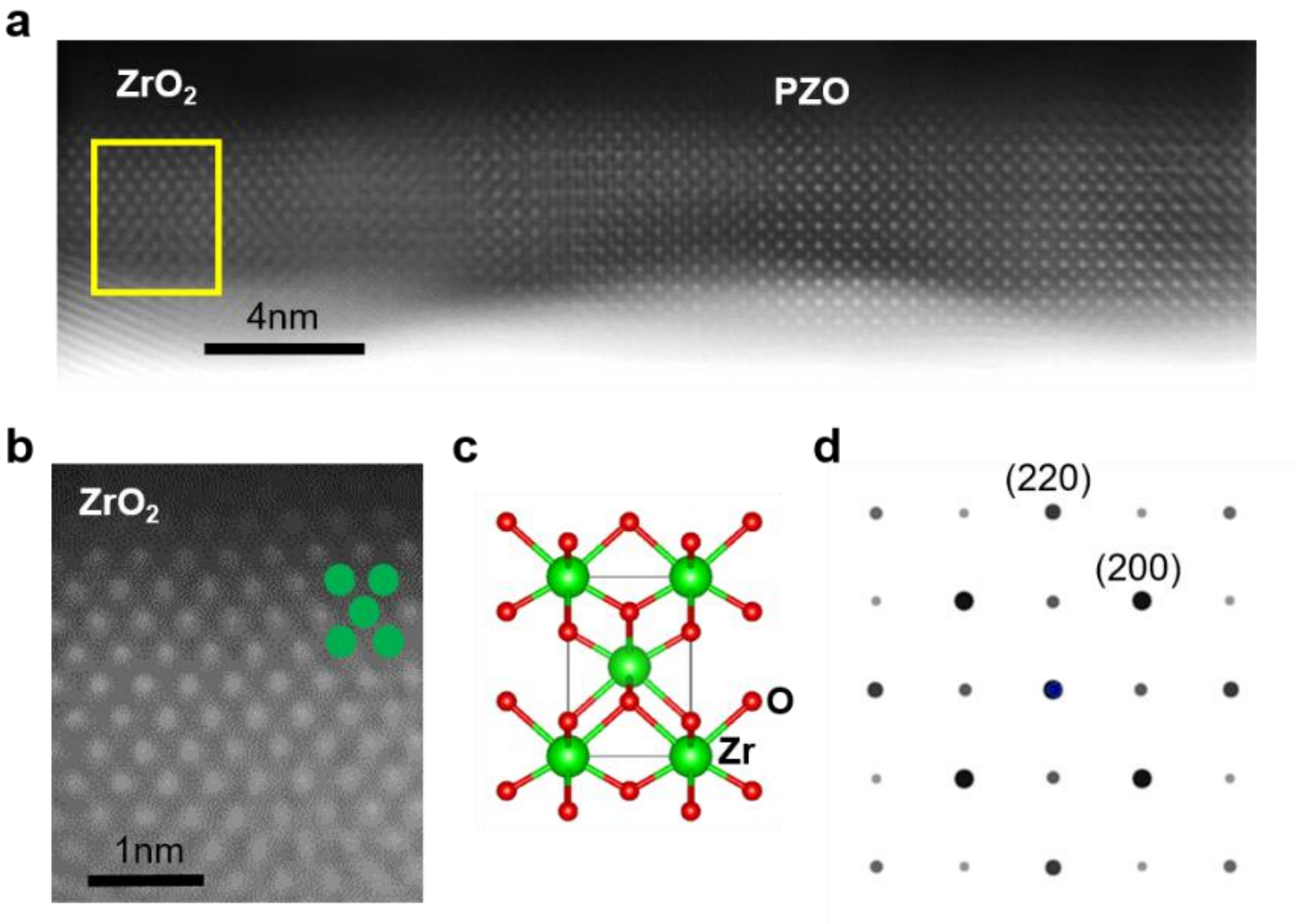

**Figure S9: Identification of $ZrO_2$ in the 5 nm thick free-sheet.** (a) Cross-section HAADF image of the 5 nm thick free-sheets transferred to a fused silica substrate, showing a $ZrO_2$ island on the left side. (b) Enlarged view of the yellow window marked in (a). The atomic structure corresponds to the *a*-axis projection of tetragonal $ZrO_2$ with the *c*-axis pointing up. Green dots mark the positions of Zr atoms. (c) Unit cell model of tetragonal $ZrO_2$ projected along the *a*-axis with the *c*-axis pointing up (structural data from Ref. [13]. (d) Corresponding [001] zone-axis kinematical electron diffraction pattern used to index $ZrO_2$ reflections in Figure 4a in main text.

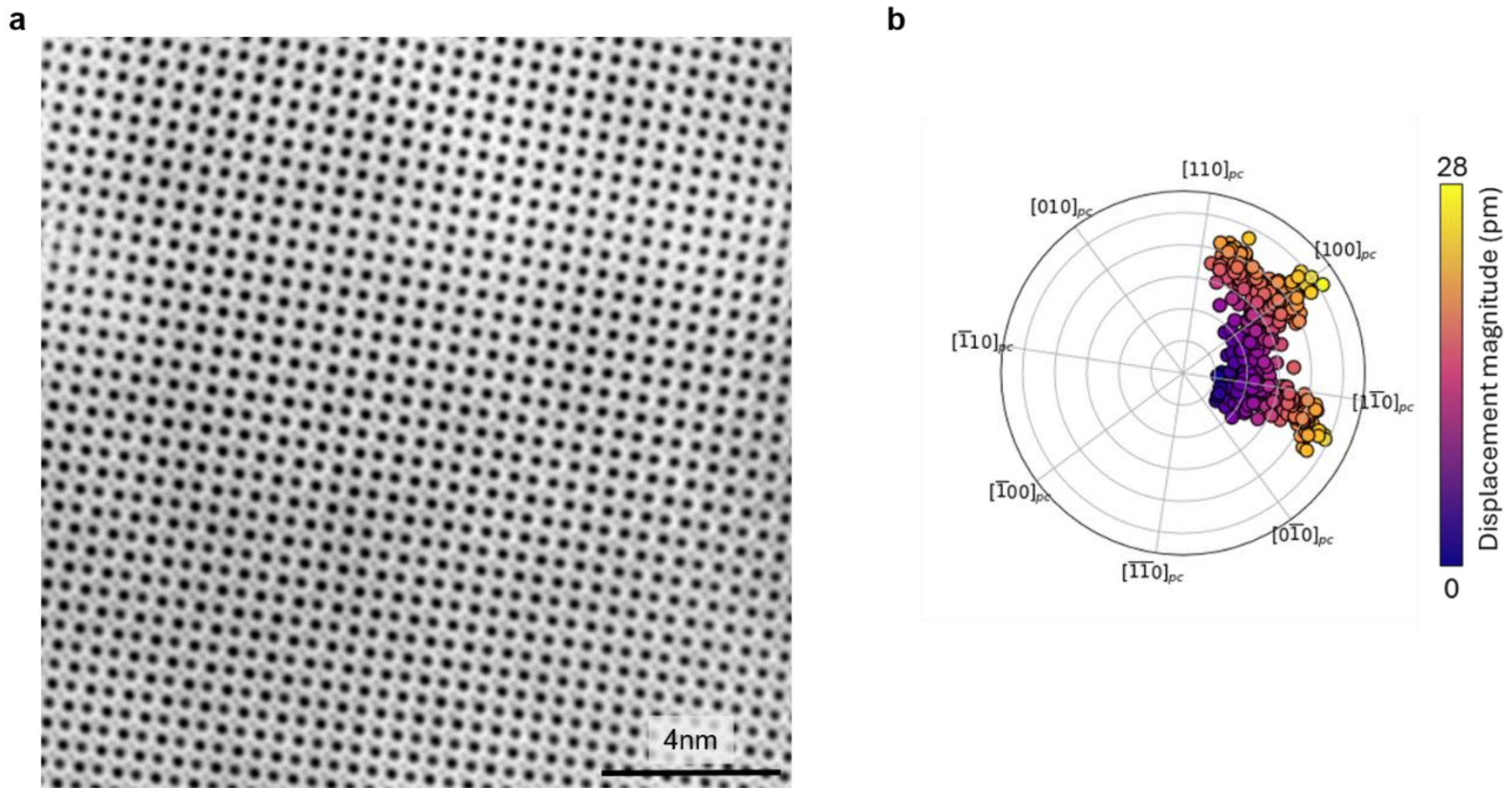

**Figure S10:** (a) Source image and (b) corresponding polar plot, of the 5 nm thick free-sheet (see Figure 5 in main text).

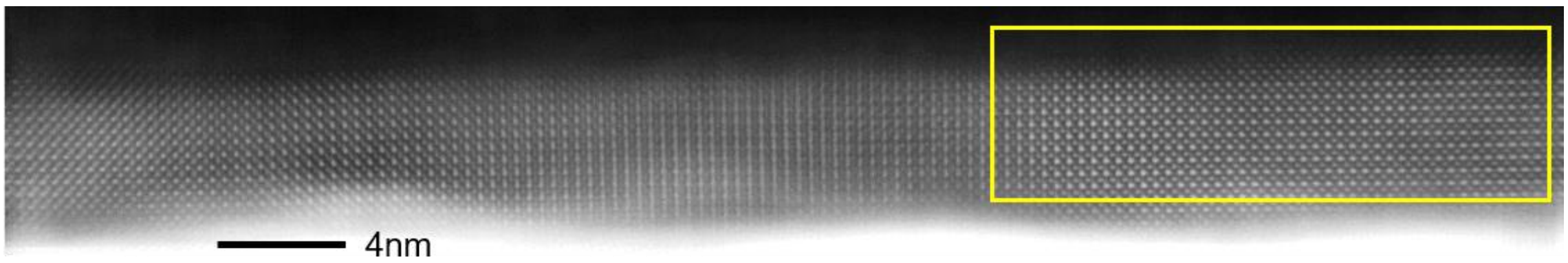

**Figure S11:** HAADF cross-section image of the 5 nm thick free-sheet. The area selected for polar Pb displacement mapping is marked by the yellow window. Contrast variations out of the selected window are due misorientations caused by the rippled microstructure of the free-sheets.